\documentclass[british,a4paper,twocolumn,9pt]{extarticle}

\makeatletter
\usepackage{fontspec}
\usepackage{microtype}

\usepackage{amsmath}
\usepackage{amssymb}
\usepackage{amsthm}
\usepackage{mathrsfs}
\usepackage{mathtools}
\usepackage{unicode-math}

\usepackage[en-GB]{datetime2}
\DTMlangsetup[en-GB]{ord=omit}

\usepackage{geometry}
\newif\ifJQP@shorttitleset
\JQP@shorttitlesetfalse
\newif\ifJQP@shortauthorset
\JQP@shortauthorsetfalse
\newcommand\theshorttitle{}
\newcommand\theshortauthor{}
\newcommand\shorttitle[1]{\renewcommand\theshorttitle{#1}\JQP@shorttitlesettrue}
\newcommand\shortauthor[1]{\renewcommand\theshortauthor{#1}\JQP@shortauthorsettrue}

\AtBeginDocument{%
  \ifJQP@shorttitleset
  \else
    \renewcommand\theshorttitle{\@title}%
  \fi
  \ifJQP@shortauthorset
  \else
    \renewcommand\theshortauthor{\@author}%
  \fi
}

\usepackage{lastpage}
\usepackage{fancyhdr}

\fancypagestyle{plain}{

  \fancyhead{}\fancyfoot{}
  \fancyfoot[R]{\sffamily\bfseries\thepage\ /\ \pageref*{LastPage}}
}

\usepackage{titling}
\pretitle{\noindent\begin{minipage}{\textwidth}\raggedright\Huge\bfseries\boldmath
\color[rgb]{0,0,0.8}%
}
\posttitle{\end{minipage} \vskip 1em%
}
\preauthor{\noindent\begin{minipage}{\textwidth}}
\postauthor{\end{minipage}}
\predate{\vskip 1em\noindent\Large\sffamily}
\postdate{\vskip 0.6em}

\usepackage{tcolorbox}
\definecolor{abstractboxcolor}{cmyk}{0.1,0,0,0}
\newtcolorbox{abstractbox}{
  arc=0pt,
  boxrule=0pt,
  colback=abstractboxcolor,
  boxsep=0.5em,
  left=0pt, right=0pt, bottom=0pt, top=0pt,
  width=\columnwidth
}
\let\abstract\relax
\newcommand{\theabstract}{No abstract, please call the \texttt{\textbackslash{}abstract} command.}
\newcommand\abstract[1]{\renewcommand\theabstract{#1}}

\usepackage{titlesec}
\titleformat{\section}[block]{\bfseries\boldmath\Large}{}{0.0em}{}
\titlespacing*{\section}{0pt}{0.8em plus 0ex minus 0ex}{0.0em plus 0.ex}
\titleformat{\subsection}[block]{\bfseries\boldmath\large}{}{0.0em}{}
\titlespacing*{\subsection}{0pt}{0.8em plus 0ex minus 0ex}{0.0em plus 0.ex}

\usepackage[%
  bookmarks=true,
  colorlinks,
  linkcolor=blue,
  urlcolor=blue,
  citecolor=blue,
  plainpages=false,
  pdfpagelabels,
  final,
  breaklinks=true
]{hyperref}

\usepackage{authblk}

\newcommand{\email}[2][]{\affil[#1]{\href{mailto:#2}{#2}}}

\usepackage{orcidlink}

\usepackage{graphicx}
\usepackage{subcaption}
\DeclareCaptionLabelSeparator{vbar}{\ |\ }
\DeclareCaptionLabelFormat{bold}{\textbf{#2}}
\renewcommand{\figurename}{Fig.}

\usepackage[capitalize]{cleveref}

\usepackage{siunitx}

\usepackage[
  backend=biber,
  style=nature,
  date=year,
  intitle=true,
  sortlocale=en_US,
  url=false,
  doi=false,
  eprint=false,
  isbn=false,
]{biblatex}

\DeclareFieldFormat[inbook]{title}{#1}
\DeclareFieldFormat[incollection]{title}{#1}

\let\cite\autocite

\DeclareFieldFormat{doi/url-link}{%
\ifhyperref
  {%
    \iffieldundef{doi}
      {%
        \iffieldundef{url}
          {\@firstofone}
          {\href{\thefield{url}}}%
      }
      {\href{https://doi.org/\thefield{doi}}}%
  }
  {\@firstofone}%
    {#1}%
}
\letbibmacro{orig-maintitle+booktitle}{maintitle+booktitle}
\letbibmacro{orig-title}{title}
\renewbibmacro*{maintitle+booktitle}{%
  \printtext[doi/url-link]{%
    \usebibmacro{orig-maintitle+booktitle}%
  }%
}
\renewbibmacro*{title}{%
  \printtext[doi/url-link]{%
    \usebibmacro{orig-title}%
  }%
}

\AtBeginBibliography{\sffamily}

\defbibfilter{onlymain}{%
  segment=0
}
\defbibfilter{onlymethods}{%
  not segment=0
}

\usepackage{doi}
\makeatother

\usepackage{xspace}

\usepackage{ifthen}

\usepackage[title]{appendix}

\usepackage[svgnames]{xcolor}

\newcommand*{\secref}[1]{Section \nameref{#1}}

\newcommand*{\Eref}[1]{Extended Data \cref{#1}}

\usepackage{tabularx}
\usepackage{xltabular}
\usepackage{booktabs}
\usepackage{multirow}
\usepackage{threeparttable}

\usepackage{paralist}
\usepackage{enumitem}

\usepackage[version=4]{mhchem}
\usepackage{siunitx}
\DeclareSIUnit\angstrom{\text{Å}}
\DeclareSIUnit\celsius{\text{\textdegree}C}
\usepackage{braket}
\usepackage{derivative}
\usepackage{nth}

\usepackage[
  shortcuts=abbreviations,
]{glossaries-extra}
\glsdisablehyper

\glsaddkey
{hyphenated}
{\relax}
{\glsentryhyph}
{\Glsentryhyph}
{\glshyph}
{\Glshyph}
{\GLShyph}
\newcommand*{\abh}{\glshyph}

\glsnoexpandfields
\newabbreviation[longplural={\glsxtrlong{2deg}es}]{2deg}{2DEG}{two-dimensional electron gas}
\GlsXtrSetField{2deg}{recordcount}{14}
\newabbreviation[longplural={\glsxtrlong{2dhg}es}]{2dhg}{2DHG}{two-dimensional hole gas}
\GlsXtrSetField{2dhg}{recordcount}{4}
\newabbreviation{3d}{3D}{three-dimensional}
\GlsXtrSetField{3d}{recordcount}{2}
\newabbreviation{ahe}{AHE}{anomalous Hall effect}
\GlsXtrSetField{ahe}{recordcount}{1}
\newglossaryentry{aiida}{name={AiiDA},text={\texttt{AiiDA}},category={index},description={}}
\newglossaryentry{aqe}{text={\texttt{aiida-quantumespresso}},name={aqe},category={index},description={}}
\newglossaryentry{aww}{text={\texttt{aiida-wannier90-workflows}},name={aww},category={index},description={}}
\newglossaryentry{bs}{name={band structure},category={index},description={}}
\newabbreviation{bcd}{BCD}{Berry curvature dipole}
\GlsXtrSetField{bcd}{recordcount}{36}
\newglossaryentry{bc}{name={Berry curvature},hyphenated={Berry-curvature},category={index},description={}}
\newglossaryentry{bp}{name={Berry phase},category={index},description={}}
\newglossaryentry{blochwfc}{name={Bloch wave function},category={index},description={}}
\newabbreviation{bte}{BTE}{Boltzmann transport equation}
\GlsXtrSetField{bte}{recordcount}{2}
\newabbreviation{bz}{BZ}{Brillouin zone}
\GlsXtrSetField{bz}{recordcount}{8}
\newglossaryentry{cb}{text={conduction band},hyphenated={conduction-band},name={cb},category={index},description={}}
\newabbreviation{cbm}{CBM}{conduction band minimum}
\GlsXtrSetField{cbm}{recordcount}{7}
\newabbreviation{cod}{COD}{Crystallography Open Database}
\GlsXtrSetField{cod}{recordcount}{4}
\newabbreviation{crta}{CRTA}{constant relaxation time approximation}
\GlsXtrSetField{crta}{recordcount}{1}
\newglossaryentry{defacto}{name={\textit{de facto}},category={index},description={}}
\newabbreviation[hyphenated={density-functional-theory}]{dft}{DFT}{density functional theory}
\GlsXtrSetField{dft}{recordcount}{12}
\newabbreviation{dos}{DOS}{density of states}
\GlsXtrSetField{dos}{recordcount}{2}
\newglossaryentry{es}{name={electronic structure},hyphenated={electronic-structure},category={index},description={}}
\newglossaryentry{fe}{name={Fermi energy},category={index},description={}}
\newglossaryentry{firstprin}{name={first principles},hyphenated={first-principles},category={index},description={}}
\newabbreviation{ht}{HT}{high-throughput}
\GlsXtrSetField{ht}{recordcount}{8}
\newabbreviation{icsd}{ICSD}{Inorganic Crystal Structure Database}
\GlsXtrSetField{icsd}{recordcount}{4}
\newglossaryentry{julia}{name={Julia},text={\texttt{Julia}},category={index},description={}}
\newglossaryentry{kpt}{name={$\mathbf{k}$-point},category={index},description={}}
\newabbreviation{ks}{KS}{Kohn-Sham}
\GlsXtrSetField{ks}{recordcount}{12}
\newabbreviation{ldos}{LDOS}{local density of states}
\GlsXtrSetField{ldos}{recordcount}{3}
\newabbreviation{mc3d}{MC3D}{Materials Cloud three-dimensional structure database}
\GlsXtrSetField{mc3d}{recordcount}{6}
\newabbreviation{mlwf}{MLWF}{maximally localised Wannier function}
\GlsXtrSetField{mlwf}{recordcount}{14}
\newabbreviation{mpds}{MPDS}{Materials Platform for Data Science}
\GlsXtrSetField{mpds}{recordcount}{4}
\newabbreviation{mrwf}{MRWF}{manifold-remixed Wannier function}
\GlsXtrSetField{mrwf}{recordcount}{11}
\newglossaryentry{nlh}{text={nonlinear Hall},name={nlh},category={index},description={}}
\newabbreviation{nlhe}{NLHE}{nonlinear Hall effect}
\GlsXtrSetField{nlhe}{recordcount}{9}
\newabbreviation{nscf}{NSCF}{non-self-consistent field}
\GlsXtrSetField{nscf}{recordcount}{1}
\newabbreviation{pd}{PD}{projectability disentanglement}
\GlsXtrSetField{pd}{recordcount}{2}
\newabbreviation{pdwf}{PDWF}{projectability-disentangled Wannier function}
\GlsXtrSetField{pdwf}{recordcount}{7}
\newabbreviation{pf}{PF}{power factor}
\GlsXtrSetField{pf}{recordcount}{19}
\newabbreviation{pp}{PP}{pseudopotential}
\GlsXtrSetField{pp}{recordcount}{1}
\newglossaryentry{python}{text={\texttt{Python}},name={python},category={index},description={}}
\newabbreviation{qe}{\texttt{QE}}{\texttt{Quantum ESPRESSO}}
\GlsXtrSetField{qe}{recordcount}{2}
\newabbreviation{ram}{RAM}{random-access memory}
\GlsXtrSetField{ram}{recordcount}{1}
\newabbreviation{rta}{RTA}{relaxation time approximation}
\GlsXtrSetField{rta}{recordcount}{1}
\newabbreviation{scf}{SCF}{self-consistent field}
\GlsXtrSetField{scf}{recordcount}{3}
\newabbreviation{she}{SHE}{spin Hall effect}
\GlsXtrSetField{she}{recordcount}{2}
\newabbreviation[hyphenated={spin-orbit-coupling}]{soc}{SOC}{spin-orbit coupling}
\GlsXtrSetField{soc}{recordcount}{11}
\newabbreviation{sssp}{SSSP}{standard solid-state pseudopotentials}
\GlsXtrSetField{sssp}{recordcount}{1}
\newabbreviation{te}{TE}{thermoelectric}
\GlsXtrSetField{te}{recordcount}{25}
\newabbreviation{trs}{TRS}{time reversal symmetry}
\GlsXtrSetField{trs}{recordcount}{1}
\newglossaryentry{vb}{text={valence band},hyphenated={valence-band},name={vb},category={index},description={}}
\newabbreviation{vbm}{VBM}{valence band maximum}
\GlsXtrSetField{vbm}{recordcount}{10}
\newglossaryentry{vcb}{text={valence plus conduction band},hyphenated={valence-plus-conduction-band},name={vcb},category={index},description={}}
\newabbreviation{w90}{\texttt{W90}}{\texttt{Wannier90}}
\GlsXtrSetField{w90}{recordcount}{3}
\newglossaryentry{wjl}{name={Wannier.jl},text={\texttt{Wannier.jl}},category={index},description={}}
\newglossaryentry{wi}{name={Wannier interpolation},category={index},description={}}
\newabbreviation{wf}{WF}{Wannier function}
\GlsXtrSetField{wf}{recordcount}{15}
\newglossaryentry{wfse}{text={Wannier-function software ecosystem},name={wfse},category={index},description={}}
\glsxtrenablerecordcount
\GlsXtrSetRecordCountAttribute{abbreviation}{3}

\DeclareCiteCommand{\Rcite}
  {\ifnumgreater{\value{citetotal}}{1}{Refs.\addnbspace}{Ref.\addnbspace}}
  {\usebibmacro{citeindex}\bibhyperref{\printfield{labelnumber}}}
  {\multicitedelim}
  {}

\usepackage{relsize}
\newcommand{\smallunderscore}{\textscale{.5}{\textunderscore}}

\makeatletter
\DeclareRobustCommand\onedot{\futurelet\@let@token\@onedot}
\def\@onedot{\ifx\@let@token.\else.\null\fi\xspace}

\def\eg{e.g\onedot}
\def\ie{i.e\onedot}
\def\etc{etc\onedot}
\def\wrt{w.r.t\onedot}
\makeatother

\newcommand{\psich}{%
PSI Center for Scientific Computing, Theory and Data, Paul Scherrer Institute,
5232 Villigen PSI, Switzerland%
}
\newcommand{\cam}{%
Theory of Condensed Matter, Cavendish Laboratory, University of Cambridge,
Cambridge CB3 0US, United Kingdom%
}

\newcommand{\bk}{\symbf{k}}
\newcommand{\br}{\symbf{r}}
\newcommand{\bR}{\symbf{R}}
\newcommand{\bZero}{\symbf{0}}
\newcommand{\bP}{\symbf{P}}

\newcommand{\ef}{E_{\mathrm{F}}}

\newcommand{\fnk}{f_{n\bk}}

\newcommand{\wnR}{w_{n \bR}}
\newcommand{\wmZero}{w_{m \bZero}}

\newcommand*{\kappal}{\kappa_{\textrm{l}}}

\newcommand{\materialclass}[1]{\textbf{#1}.\xspace}

\title{Charting the electronic structure of experimentally known inorganic crystals}

\author[1]{Junfeng Qiao\,\orcidlink{0000-0003-3728-0109}}
\author[1]{Giovanni Pizzi\,\orcidlink{0000-0002-3583-4377}}
\author[2,*]{Nicola Marzari\,\orcidlink{0000-0002-9764-0199}}

\affil[1]{\psich}
\affil[2]{\cam}
\email[*]{nm901@cam.ac.uk}

\shortauthor{J.~Qiao, G.~Pizzi, N.~Marzari}

\hypersetup{
  pdftitle={\thetitle},
  pdfauthor={\theshortauthor},
  pdfkeywords={electronic structure, Wannier functions, high throughput, materials discovery},
}

\date{21 December 2026}

\abstract{%
  Powered by recent algorithmic developments, we systematically calculate the
    Kohn-Sham band structure of unique, stoichiometric, inorganic, and
    experimentally known crystalline solids.
  Once materials that are predicted to be magnetic or that contain lanthanides or
    actinides are discarded, we are left with \num{24020} crystals; we capture the
    electronic structure of \num{22085} of these with $\sim$\num{2} million
    \alp{mlwf}.
  Thanks to this exact mapping and most compact representation, we are able to
    perform the ultra-fine \al{bz} integrations needed to compute numerically
    precise properties, and demonstrate here their power in three distinct
    applications: identifying high-performance thermoelectrics, discovering
    candidate materials with large \ab{nlh} responses, and designing
    heterostructures that host \alp{2deg}.
  In addition, the curated data, the full database, and the entire provenance
    tree of all calculations are openly distributed, showcasing complete
    accessibility and reproducibility, and supporting further efforts in machine
    learning and materials discovery.
  The work highlights the power of electronic-structure driven and Wannier-based
    approaches in accelerating computational materials discovery for complex
    properties.
}

\begin{document}

\maketitle

\glsresetall

The design and discovery of novel materials drive progress in condensed matter
  physics and materials science, as well as technological applications ranging
  from topological materials to nitride semiconductors, lithium-ion batteries,
  and metal-organic perovskites, to name a few\cite{Marzari2021}.
Materials discovery often relied on chemical intuition, trial and error, and
  significant resources devoted to synthesis and characterization.
In the past two decades, thanks to the steady increase in computational power,
  the broad availability of reliable software for quantum simulations, and often,
  if not always, reasonable accuracy in predictions, \abh{firstprin} calculations
  have instead been broadly applied to this
  challenge~\cite{jain_high-throughput_2011,curtarolo_aflow_2012,
    curtarolo_high-throughput_2013,saal_materials_2013}.
The appeal is that, without relying on empirical parameters, simulations can
  scan vast swathes of materials space in the search for those elusive
  breakthroughs.
Among \abh{firstprin} methods, \ab{dft}\cite{Jones2015,Marzari2021} has become
  prevalent, yielding advances across a wide spectrum of systems, from
  high-pressure hydride superconductors\cite{wang_materials_2015} to Weyl
  semimetals\cite{Weng2015}, lead-free
  photovoltaics\cite{volonakis_lead-free_2016}, high-entropy
  alloys\cite{oses_high-entropy_2020}, lithium-ion
  batteries\cite{wang_design_2015,tian_promises_2021}, and
  thermoelectrics\cite{zhao_ultralow_2014}.

Here, we take the view that predicting novel materials---namely phases stable
  at given thermodynamic conditions---remains a major challenge for
  \abh{firstprin} methods, and we instead focus on precisely\cite{Lejaeghere2016}
  predicting the properties of experimentally known materials that remain
  uncharacterised, particularly those that elude intuition and depend sensitively
  on fine details of the electronic structure.

For this reason, we start from the \ab{mc3d}\cite{huber_mc3d_2025}, which is a
  collection of \ab{dft}[-optimised], unique, stoichiometric, and
  \emph{experimentally known} inorganic materials, obtained by merging and
  deduplicating three major crystallographic databases
  (\as{mpds}\cite{Blokhin2018}, \as{cod}\cite{Grazulis2012},
  \as{icsd}\cite{Zagorac2019}).
Given that materials feasibility is granted, we focus instead on novel
  electronic properties that are challenging to calculate.
Thanks to recent progress\cite{Qiao2023a,Qiao2023b} in the automated
  determination of \abp{mlwf}\cite{Marzari1997,Souza2001,Marzari2012}, we can
  readily map the \ab{es} of arbitrary materials onto a minimal yet exact
  real-space representation that faithfully describes and interpolates the
  occupied and low-lying unoccupied band structure.
These \abp{pdwf}\cite{Qiao2023a} resemble localised $s/p/d$ atomic orbitals,
  but reproduce by construction the target band structure, and they can be
  remixed into linear combination that describe only manifolds of
  choice\cite{Qiao2023b}, \eg, the occupied bands of a semiconductor or an
  insulator.
Moreover, \abp{wi}\cite{Lee2005,Yates2007} enable precise and efficient
  calculation of many quantum-mechanical operators in the \ab{bz}.
In fact, the high computational cost of such numerical integrations has made
  \abp{wi} the \ab{defacto} standard for evaluating diverse materials properties,
  from the \ab{bc} physics of anomalous/spin Hall
  conductivity\cite{Wang2006,Qiao2018} to topological
  numbers\cite{Gresch2017,Wu2018}, electron-phonon limited
  conductivity\cite{Ponce2020}, and superconductivity\cite{Margine2013}.

In this work, we construct two large-scale \ab{ht} \ab{mlwf} databases,
  starting from the \ab{mc3d} database of experimentally known inorganics:
  \num{22085} metals or insulators (\abp{vcb}) using \abp{pdwf}\cite{Qiao2023a},
  and \num{5032} insulators (\abp{vb} and \abp{cb}, separately) using
  \abp{mrwf}\cite{Qiao2023b}, collecting in total $\sim$\num{2} million
  \abp{mlwf} and $\sim$\num{30000} Hamiltonians.
These databases provide compact, reusable representations of the \ab{es}, from
  which a wide range of materials properties can be computed efficiently and with
  controlled precision, at a scale not accessible to direct first-principles
  calculations.
This goes beyond conventional databases, where only the final computed
  properties are stored.
They thus provide a foundation for discovering materials with novel
  functionalities.
We demonstrate such power with three applications, dedicated to
  thermoelectrics, nonlinear Hall materials, and candidate heterostructures
  hosting \alp{2deg} at their interfaces.
\section{Results}
\subsection{Overview}\label{sec:db}

\begin{figure*}[t!]
  \centering
  \includegraphics[width=\linewidth]{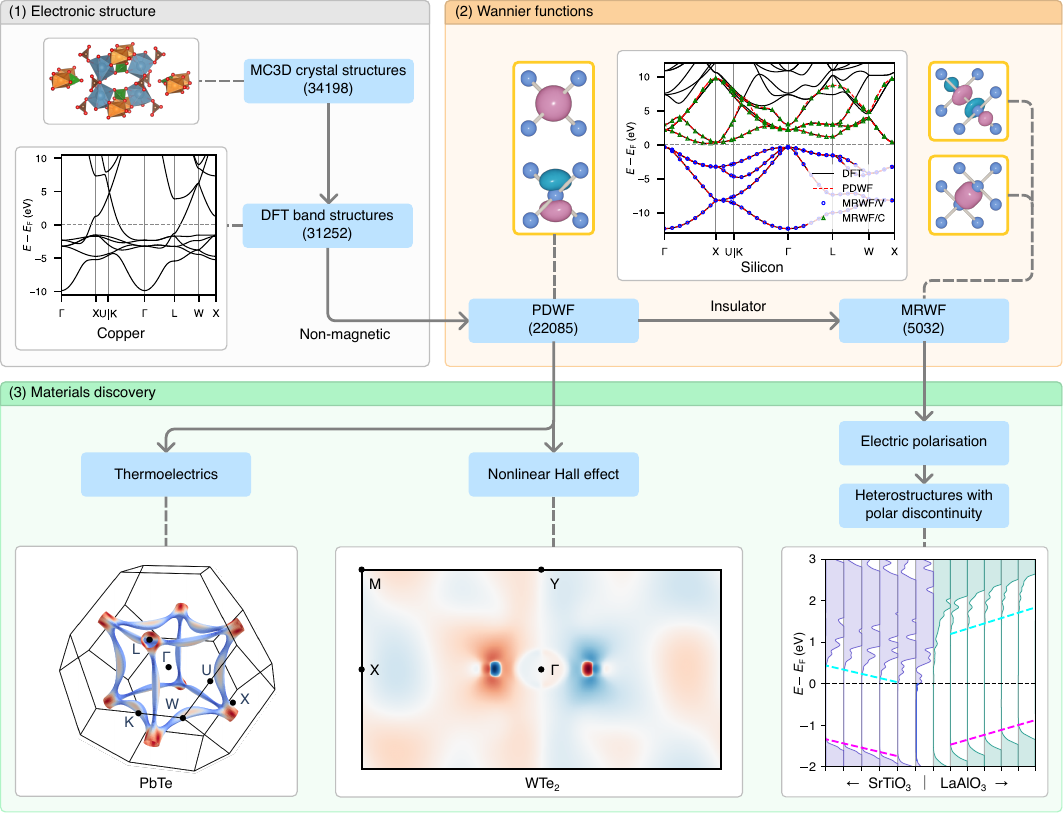}
  \caption{Flow chart for this work.
    The numbers in parentheses inside the blue boxes are the numbers of unique
      structures considered.
    We start from the \al{ks} \af{dft} \abp{bs} for materials in the \af{mc3d},
      then construct \afp{wf} databases using \ab{pd} (\as{pdwf}) for the \abp{vcb}
      of insulators or metals, and manifold remixing (\as{mrwf}) to separate the
      \abp{vb} and \abp{cb} of insulators (labelled MRWF/V for \abp{vb}, and MRWF/C
      for \abp{cb} in the \ab{bs} legend).
    \Alp{pdwf} usually resemble $s/p/d$-like orbitals, while \alp{mrwf} closely
    resemble bonding (anti-bonding) orbitals for the valence (conduction) bands of
    insulators.
    We then carry out three post-processing steps for materials discovery,
      screening for optimal \alp{te}, \ab{nlh} materials, and candidate heterostructures with
      polar discontinuities.
    The three lower figures highlight key \abh{es} features of prototypical
      materials: the Fermi surface of the thermoelectric material \ce{PbTe} (coloured
      by the norm of the band velocity); the \ab{bc} (red/blue for positive/negative)
      in the \al{bz} of a \ce{WTe2} monolayer for \al{nlhe}; the \ab{ldos} of a
      \ce{LaAlO3}|\ce{SrTiO3} heterostructure interface (the dashed lines are the
      \al{vbm}/\al{cbm} of each layer, and $E_{\textrm{F}}$ is the Fermi energy) for
      the emergence of charge reconstruction and a \al{2deg} at the interface.
  }
  \label{fig:elgen}
\end{figure*}

\Cref{fig:elgen} highlights the workflow for this study.
We calculate the \ab{ks} \abp{bs} for \num{34198} \ab{mc3d} materials
  (\texttt{PBEsol-v1} version), yielding \num{31252} \abp{bs} (\num{24020}
  non-magnetic, \num{7232} collinear magnetic).
This corresponds to an essentially complete coverage of all known inorganic
  compounds with primitive cells containing up to 64 atoms\cite{huber_mc3d_2025}
  (Supplementary Information Part I Fig.~1), with the only
  exception of lanthanides and actinides, where strong on-site correlations
  exceed the accuracy of \ab{dft} methods.
Due to the challenge of systematically exploring magnetic
  configurations\cite{ponet_energy_2024}, we focus here on non-magnetic case and
  successfully build a \abp{mlwf} database for \num{22085} materials using
  \ab{pd}\cite{Qiao2023a}.
We also construct a second database via manifold remixing\cite{Qiao2023b} for a
  subset of \num{5032} insulators, consisting of two separate sets of \abp{mlwf}
  for the valence and \abp{cb}, respectively.
The quality of these databases is validated by comparing the
  Wannier-interpolated \ab{bs} against the original \ab{ks} \ab{bs}, showing
  excellent agreement with \unit{\milli\electronvolt} precision (Supplementary Information Part I Sections~2.1 and~3.1).
The Wannier Hamiltonians, position operators, and real-space \abp{mlwf} provide
  the first core result; they are much more compact than the original Bloch
  representation, allowing to fully capture the \ab{es} with low-dimensional
  matrices.

An appealing feature of \abp{wf} is that the gauge-invariant part of the
  \ab{wf} spread for occupied bands equals the trace of the quantum weight, the
  integral of the quantum metric over the \ab{bz}\cite{Marzari1997,
    Onishi2025,Verma2026}.
As this quantity is available from the database, we plot its distribution for
  the \abh{vb} \abp{mrwf} in \Eref{fig:quantum_weight}, revealing a statistical
  evidence for a lower limit of around \qty{0.36}{\angstrom^2} across \abp{wf}
  and a linear decrease between the upper statistical envelope of the quantum
  weight and the \ab{ks} band gap.
The fluctuations of the position operator impose the lower limit, since these
  are intrinsically non-commutative; the linear relation can be attributed to the
  interactions between the \ab{vb} and \ab{cb}, which is stronger (thus leading
  to a larger quantum metric) when the band gap is smaller.
Other statistics can be found in Supplementary Information Part~I.

These databases seamlessly enable three downstream analyses as paradigmatic
  examples: thermoelectric screening (\secref{sec:thermo}), discovery of \ab{nlh}
  materials (\secref{sec:nlhe}), and heterostructures for polar discontinuities
  and \alp{2deg} (\secref{sec:polar}).
The first two cases are carried out efficiently with \ab{wi} techniques using
  \abp{pdwf} Hamiltonians; the third uses the \abh{vb} \abp{mrwf}.
\subsection{Thermoelectrics}\label{sec:thermo}

\begin{figure*}[t!]
  \centering
  \includegraphics[width=\linewidth]{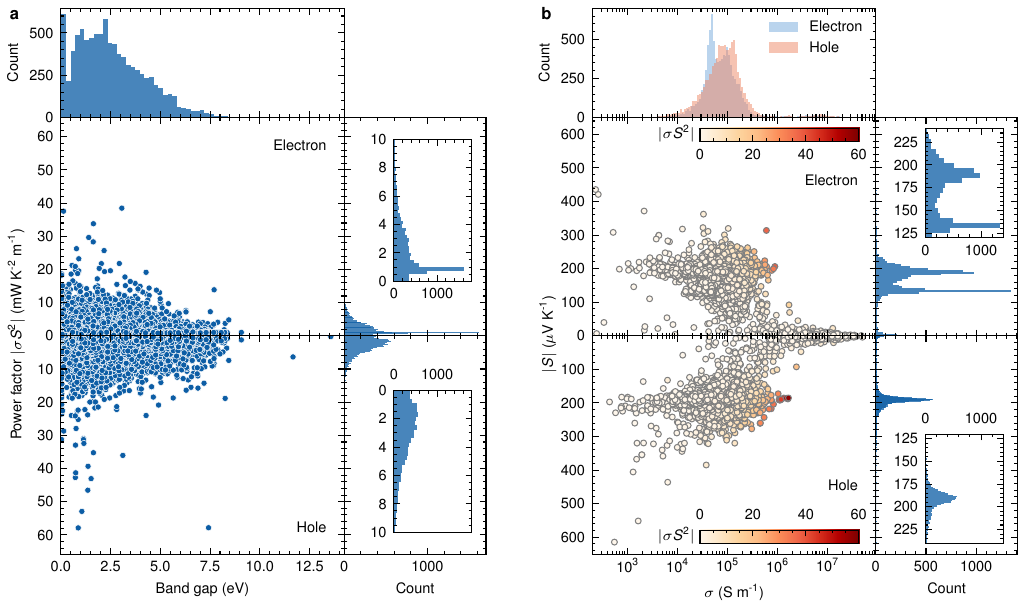}
  \begin{subcaptiongroup}
    \phantomsubcaption\label{fig:te_statistics&pf_gap}
    \phantomsubcaption\label{fig:te_statistics&s_sigma_pf}
  \end{subcaptiongroup}
  \caption{\textbf{\Al{te} properties.}
    \subref{fig:te_statistics&pf_gap}, Scatter plots of the absolute value of the
      \al{pf} $|\sigma S^2|$ \wrt \al{ks} band gap for electron and hole doping.
    The top panel shows the histogram of the \al{ks} band gap (the $x$-axis
      quantity); the two right panels show the histograms of $|\sigma S^2|$ (the
      $y$-axis quantity) for electron and hole doping, respectively, and the insets
      show the zoom-in of the histograms.
    \subref{fig:te_statistics&s_sigma_pf}, Scatter plots of the absolute value of
      the Seebeck coefficient $|S|$ \wrt conductivity $\sigma$, coloured by the value
      of $|\sigma S^2|$ in units of
      \unit[per-mode=symbol]{\milli\watt/\kelvin\squared/\meter}, for electron and
      hole doping, respectively.
    The top and right panels are the histograms of $\sigma$ and $|S|$,
      respectively.
    The thermoelectric properties are computed with the doping range of
      \qtyrange{0}{1e20}{\cm^{-3}} and temperature range of
      \qtyrange{100}{600}{\kelvin}.
  }
  \label{fig:te_statistics}
\end{figure*}

\Abp{te} are materials that interconvert heat and electric
  current\cite{Yan2022}.
The figure of merit $zT = {\sigma S^{2} T}/{ \kappa }$ is a dimensionless
  number often adopted to measure conversion efficiency, where $\sigma$,
  $\kappa$, $S$, and $T$ are, respectively, the electrical conductivity, thermal
  conductivity, Seebeck coefficient, and temperature.
A good \ab{te} should have a large \ab{pf} $\sigma S^2$ and a small thermal
  conductivity $\kappa$ to maximise $zT$; the lattice contribution $\kappal$ can
  be substantially reduced, with a limited penalty on the electronic transport,
  by phonon engineering\cite{Nolas2001PGEC,Takabatake2014,Biswas2012}, and can
  even be intrinsically ultralow in strongly anharmonic crystals\cite{Zhao2014}.
In this work, we focus on screening materials with large \abp{pf} within the
  \ab{rta}, as \ab{pf} is both critical for \abp{te} and computationally
  manageable for \ab{ht} calculations\cite{Zebarjadi2012,Gorai2017}.
A full prediction of $zT$ requires $\kappal$, from either expensive calculation
  of phonon-phonon interactions, or simplified models which often incur
  order-of-magnitude uncertainties that would negate the benefit of precisely
  calculating the \ab{pf} from the \ab{es}.

To quantitatively describe electronic transport phenomena, a reliable approach
  is given by the \ab{bte}\cite{Scheidemantel2003,Pizzi2014}.
In practice, to numerically converge transport properties, one needs extremely
  dense \ab{bz} samplings of millions of \abp{kpt}---a task made possible by
  \abp{wi} but mostly infeasible with direct \ab{dft} calculations.
Notably, compared with other types of numerical interpolation schemes, \ab{wi}
  is especially good at resolving band edges and crossings (detailed convergence
  comparisons in Supplementary Information Part II Section~4), which are
  important for transport properties.
Therefore, based on our \ab{mlwf} database, it becomes straightforward to
  compute \ab{te} properties (Methods \secref{sec:method_thermo}).

\begin{figure*}[t!]
  \centering
  \includegraphics[width=\linewidth]{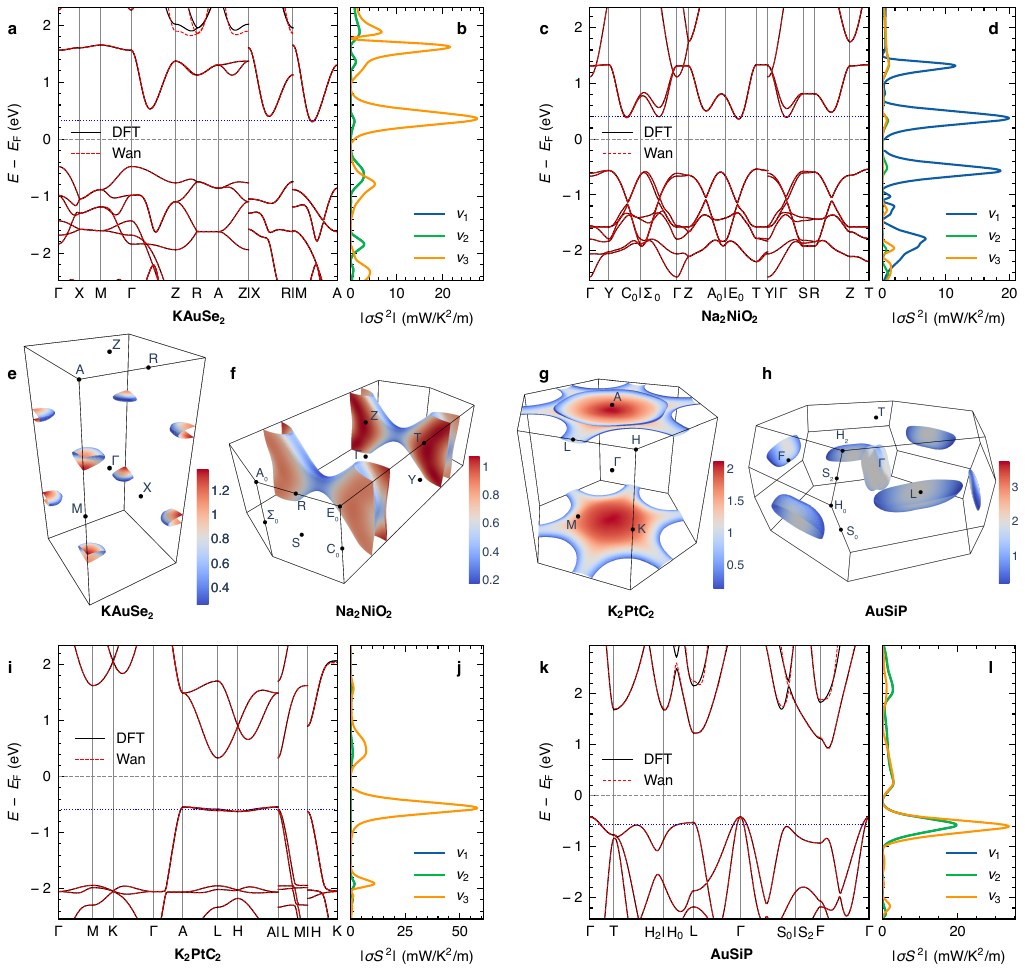}
  \begin{subcaptiongroup}
    \phantomsubcaption\label{fig:te_materials&KAuSe2&band}
    \phantomsubcaption\label{fig:te_materials&KAuSe2&pf}
    \phantomsubcaption\label{fig:te_materials&Na2NiO2&band}
    \phantomsubcaption\label{fig:te_materials&Na2NiO2&pf}
    \phantomsubcaption\label{fig:te_materials&KAuSe2&fs}
    \phantomsubcaption\label{fig:te_materials&Na2NiO2&fs}
    \phantomsubcaption\label{fig:te_materials&K2PtC2&fs}
    \phantomsubcaption\label{fig:te_materials&AuSiP&fs}
    \phantomsubcaption\label{fig:te_materials&K2PtC2&band}
    \phantomsubcaption\label{fig:te_materials&K2PtC2&pf}
    \phantomsubcaption\label{fig:te_materials&AuSiP&band}
    \phantomsubcaption\label{fig:te_materials&AuSiP&pf}
  \end{subcaptiongroup}
  \caption{\textbf{Thermoelectric materials.}
    \subref{fig:te_materials&KAuSe2&band}, Comparison of the original \al{ks}
      \abp{bs} (black lines) and Wannier-interpolated (red dashed lines) ones for
      \ce{KAuSe2}.
    \subref{fig:te_materials&KAuSe2&pf}, Absolute value of the \af{pf} \wrt
      chemical potential $\mu$ (same energy scale as
      \subref{fig:te_materials&KAuSe2&band}) at \qty{600}{\kelvin} for electron
      doping of \ce{KAuSe2}.
    Similarly, \subref{fig:te_materials&Na2NiO2&band} and
      \subref{fig:te_materials&Na2NiO2&pf}, \subref{fig:te_materials&K2PtC2&band} and
      \subref{fig:te_materials&K2PtC2&pf}, \subref{fig:te_materials&AuSiP&band} and
      \subref{fig:te_materials&AuSiP&pf} are the \abp{bs} and \abp{pf} for electron
      doping of \ce{Na2NiO2}, hole doping of \ce{K2PtC2}, and hole doping of
      \ce{AuSiP}, respectively.
    The \ab{pf} tensor is diagonalised to obtain the principal axes $v_1, v_2, v_3$
      along which the \ab{pf} is maximised.
    \subref{fig:te_materials&KAuSe2&fs}, \subref{fig:te_materials&Na2NiO2&fs},
      \subref{fig:te_materials&K2PtC2&fs}, and \subref{fig:te_materials&AuSiP&fs} are
      the Fermi surfaces of \ce{KAuSe2}, \ce{Na2NiO2}, \ce{K2PtC2}, and \ce{AuSiP},
      respectively.
    The Fermi surfaces are coloured by the norm of the band velocity.
    The Fermi surfaces are defined for a chemical potential located at few tens of
      \unit{meV} above/below the conduction/valence band edges, respectively, as
      indicated by the blue dotted lines in the corresponding \abp{bs}.
  }
  \label{fig:te_materials}
\end{figure*}

The results of such large-scale study reinforce well-known insights:
  (1)~high-performance \abp{te} are small-gap semiconductors
  (\cref{fig:te_statistics&pf_gap}), (2)~a trade-off exists between Seebeck
  coefficient and conductivity, thus maximizing the \ab{pf} requires a balance
  (\cref{fig:te_statistics&s_sigma_pf}), (3)~common features in the \ab{bs} of
  good \abp{te} include highly anisotropic \ab{vbm}/\ab{cbm}
  (\cref{fig:te_materials&K2PtC2&band}) and multiple peaks close in energy at the
  band edges (\cref{fig:te_materials&Na2NiO2&band}), (4)~low-dimensional regions
  within crystal structures (\eg, 1D chains or 2D layers embedded in 3D lattices)
  tend to induce strongly anisotropic bands and yield, as a consequence, good
  \ab{te} performance.
The third observation, in particular, is consistent with the understanding
  developed in the past decades, with the two features often named as
  ``pudding-mold bands''\cite{Kuroki2007,Isaacs2019} and ``band
  convergence''\cite{Pei2011a,Isaacs2019}, respectively.
Nevertheless, several previously unexplored materials classes emerge from our
  screening, as discussed below.

We tabulate the top 100 materials for electron and hole doping in
  Supplementary Information Part II Tables~1.3.1 and~1.4.1,
  respectively; for conciseness, we group these \num{200} cases and list them in
  \Eref{tab:TE}.
Many experimentally verified \abp{te} can be immediately recognised: the
  well-known \ce{PbSe}, \ce{GeTe}, \ce{PbSb2Te4}, \ce{Ge2Bi2Te5}, \ce{Ge5Bi2Te8},
  \ce{GeBi2Te4} for electron doping, and \ce{PbTe}, \ce{GeTe}, \ce{CuAlO2} for
  hole doping.
Furthermore, some structures have been investigated for their \ab{te}
  properties in previous \abh{firstprin} studies: \ce{Bi7Sb}, \ce{Bi3Sb},
  \ce{KMgF3}, \ce{BaC2}, \ce{AsSbO4}, \ce{RbCuO2}, and \ce{KCuO2}.
These results verify the reliability of our \ab{ht} screening and predictions.
The most notable findings are materials that have never been studied before as
  \abp{te}: thanks to the large amount of structures, we are able to group these
  into classes, in which materials share similar crystal structures, \abh{es}
  features, and give comparable \ab{te} performances.
We discuss the most promising classes in the following and validate top
  candidates with hybrid-functional calculations (Methods
  \secref{sec:method_thermo}), showing that while the band gaps are generally
  increased, the \abh{es} features and especially the \ab{te} performance remains
  well preserved.

\materialclass{\ce{A2MC2} and \ce{AMC2}}
The ternary alkali-metal transition-metal acetylides appear to be a promising
  \ab{te} family, including \ce{A2MC2} where A = \{K, Rb, Na\} (group 1 in
  periodic table) and M = \{Pt, Pd\} (group 10), or \ce{AMC2} where one of the A
  atoms is removed and the M atom is replaced by a neighbouring group 11 metal
  (Cu, Au), keeping the electron counting unchanged.
In these structures, the \ce{MC2} atoms form a set of parallel 1D chains, while
  the A atoms sit between the chains.
Such strongly anisotropic crystal structures result in large \abp{pf} for hole
  doping, thanks to the \ab{bs} anisotropy---a flat-band region at the \ab{vbm}
  inducing a high density of states and a steep-band region resulting in high
  band velocity (\cref{fig:te_materials&K2PtC2&band,fig:te_materials&K2PtC2&fs}).

\begin{figure*}[t!]
  \centering
  \includegraphics[width=\linewidth]{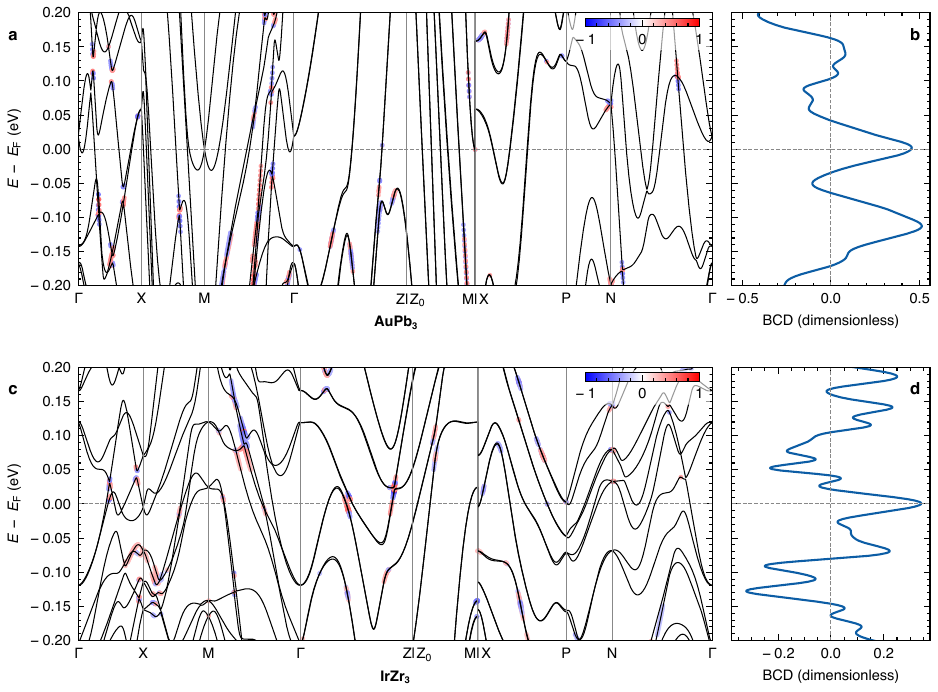}
  \begin{subcaptiongroup}
    \phantomsubcaption\label{fig:bcd_materials&AuPb3_band}
    \phantomsubcaption\label{fig:bcd_materials&AuPb3_bcd}
    \phantomsubcaption\label{fig:bcd_materials&IrZr3_band}
    \phantomsubcaption\label{fig:bcd_materials&IrZr3_bcd}
  \end{subcaptiongroup}
  \caption{\textbf{\Al{nlhe} materials.}
    \subref{fig:bcd_materials&AuPb3_band}, \Al{ks} \ab{bs} and
      \subref{fig:bcd_materials&AuPb3_bcd}, \Af{bcd} \wrt chemical potential $\mu$
      (same energy scale as \subref{fig:bcd_materials&AuPb3_band}) for \ce{AuPb3},
      which is a representative material for the intermetallics family.
    \subref{fig:bcd_materials&IrZr3_band}, \Al{ks} \ab{bs} and
      \subref{fig:bcd_materials&IrZr3_bcd}, \As{bcd} \wrt chemical potential $\mu$
      (same energy scale as \subref{fig:bcd_materials&IrZr3_band}) for \ce{IrZr3}, a
      representative material for the noncentrosymmetric superconductor family.
    \Abp{bs} are coloured by the values of \as{bcd} (in arbitrary units) at each
      \ab{kpt} and band.
  }
  \label{fig:bcd_materials}
\end{figure*}

\materialclass{\ce{AMX2} and \ce{A2MX2}}
In terms of chemical formulae, \ce{A2MX2} and \ce{AMX2} have similar patterns
  to \ce{A2MC2} and \ce{AMC2}---with a group 16 (O, S, Se) atom replacing the
  group 14 element carbon, and either a single alkali-metal atom A (Na, K, Rb,
  Cs) paired with a group 11 transition metal M (Cu, Ag, Au), or two alkali-metal
  atoms A paired with a group 10 transition metal M (Ni, Pt).
Even though the chemical formulae are similar, the crystal structures are quite
  different from the acetylides, \eg, in \ce{NaCuO2} the atoms form a corrugated
  planar lattice, resulting in an anisotropic crystal structure and an
  anisotropic \ab{bs} at the \ab{vbm}.
In \ce{KAuSe2} and \ce{Na2NiO2}, there are instead multiple band minima (with
  similar energy) close to the \ab{cbm}
  (\cref{fig:te_materials&KAuSe2&band,fig:te_materials&Na2NiO2&band}),
  contributing to a large \ab{pf} for electron doping.

\materialclass{\ce{A3AuGe4}}
Here A is again an alkali metal (K, Rb, Cs), and Ge also belongs to group 14 as
  carbon.
The \ab{bs} shows a similar signature to that of the \ce{A2MC2} family, with
  flat bands and steep bands occurring simultaneously at the \ab{vbm}.
The crystal structure consists of \ce{Ge4} tetrahedra linked by Au atoms into
  linear chains, with the alkali-metal atoms occupying the interstitial spaces.

\materialclass{\ce{AMX4}}
The \ce{AMX4} family (A = \{K, Rb, Cs\}, M = \{Cu, Ag\}, X = \{S, Se, Te\}) has
  pudding-mold bands at the \ab{cbm}, similar to the \ce{A2MC2} family at the
  \ab{vbm}.
Therefore, \ce{AMX4} are good candidates for electron doping.
Recently, an adjacent family, \ce{Rb(Zn,Cu)4As3}, has been experimentally
  verified to be good \ab{te} materials\cite{Ono2023}.
The \ce{Rb(Zn,Cu)4As3} structure consists of Rb atom layers stacking with the
  corner-sharing \ce{ZnAs4}-tetrahedron layers.
In \ce{AMX4}, it is expected that the similar patterns of \ce{MX4} tetrahedra
  surrounding the alkali atoms/layers are also advantageous for \ab{pf}.

\materialclass{Other materials}
Apart from the above-mentioned novel families, we also find well-known
  \abp{te}, \eg, \ce{PbTe}, \ce{GeTe}, \ce{GaP}, and a large class of Ge-Bi-Te
  compounds, or many oxides (\ce{BeO}, \ce{ZrO2}, \etc) that have been studied
  theoretically.
Some materials that are not grouped into a specific family still provide
  sizeable \abp{pf}, \eg, \ce{BaC2}, \ce{AuSiP}, and \ce{NaSnN} for hole doping.
\ce{BaC2} is particularly interesting due to its simple crystal structure,
  which has parallel 1D chains of Ba-\ce{C2} and thus, as expected, displays a
  pudding-mold band structure.
\ce{AuSiP} has a layered structure, with \ce{Au} atoms forming a triangular
  lattice interspersed between the corrugated honeycomb lattice formed by
  \ce{SiP}.
Such low-dimensional motifs result in anisotropic bands
  (\cref{fig:te_materials&AuSiP&fs}); moreover, in this case, multiple peaks are
  close in energy at the \ab{vbm}, causing degenerate states that are also
  beneficial for \ab{te}.
\ce{NaSnN} has a layered structure similar to \ce{AuSiP}---the Na atoms form a
  triangular lattice, while \ce{SnN} atoms form a corrugated honeycomb lattice
  (note that Si and Sn are group 14 elements, P and N are group 15 elements).
Its band structure has multiple degenerate states at the \ab{vbm} contributing
  to a large \ab{pf}.
For electron doping, \ce{KSe} and \ce{NaS}, \ce{Li(Nb,Ta)O3}, \ce{(Nb,Ta)PO5},
  \ce{Na2ReO3}, and \ce{Nb(SeBr)2} show significant features of pudding-mold
  bands at the \ab{cbm}.
\subsection{\Glsentrylong{nlhe}}\label{sec:nlhe}

\begin{figure*}[t!]
  \centering
  \includegraphics[width=\linewidth]{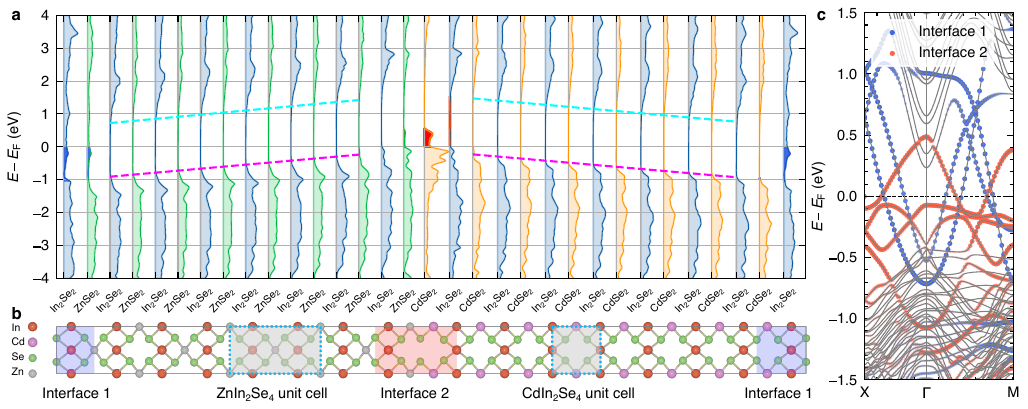}
  \begin{subcaptiongroup}
    \phantomsubcaption\label{fig:heterostructure&ldos}
    \phantomsubcaption\label{fig:heterostructure&structure}
    \phantomsubcaption\label{fig:heterostructure&band}
  \end{subcaptiongroup}
  \caption{\textbf{\ce{CdIn2Se4}|\ce{ZnIn2Se4} heterostructure.}
    \subref{fig:heterostructure&ldos}, \Ab{ldos} (\ce{In2Se2} layers in light blue,
      \ce{ZnSe2} layers in light green, \ce{CdSe2} layers in light orange), where the
      localised electron (hole) states appearing at the interfaces are shaded in blue
      (red).
    The dashed magenta and cyan lines are guides to the eye, showing the \al{vbm}
      and \al{cbm} within the bulk region.
    \subref{fig:heterostructure&structure}, Crystal structure, where the
      conventional unit cells of \ce{ZnIn2Se4} and \ce{CdIn2Se4} are highlighted by
      boxes with dashed lines.
    The other highlighted regions are interface atoms ($\pm 4$ atom layers from the
      interface).
    The remaining atoms are treated as bulk region.
    \subref{fig:heterostructure&band}, Projected \ab{bs} showing the contribution
      from interface 1 (2) in blue (red) colour.
    The size of the coloured dots is proportional to the contribution of the
      interface states to the corresponding band; the grey lines are bands
      originating from the bulk region.
    All states crossing the Fermi energy (dashed black line) come from the
      interface regions, confirming the existence of conducting states localised at
      the interfaces.
  }
  \label{fig:heterostructure}
\end{figure*}

In a conducting material, Ohm's law relates linearly the electric current to
  the applied voltage through the electrical conductivity.
In recent years, both theory\cite{Sodemann2015} and
  experiments\cite{Xu2018,Kang2019} confirmed that for certain materials, when
  the electric field alternates with frequency $\omega$ in time, nonlinear
  responses perpendicular to the electric field can arise at twice the applied
  frequency ($2\omega$); this phenomenon is the \ab{nlhe}.
Microscopically, it was demonstrated that in the low temperature and low
  frequency regime, the response coefficient is proportional to the
  \ab{bcd}\cite{Sodemann2015}, which is an intrinsic property of the
  \abp{blochwfc}.

As with other \abh{bc}[ effects] such as \ab{ahe}\cite{Nagaosa2010} and
  \ab{she}\cite{Sinova2015}, computing the \ab{bcd} is nontrivial: contributions
  arise from highly localised regions of the \ab{bz}, requiring integrals over
  very dense meshes of millions of \abp{kpt} to reach convergence, making
  \abp{wi} the only viable
  avenue\cite{Wang2006,Qiao2018,IbanezAzpiroz2018,Desai2026}.
Here we carry out an \ab{ht} study for \ab{bcd} to discover novel candidates
  carrying large \abp{nlhe}.
We list the prominent candidates in \Eref{tab:BCD}, and again group the most
  promising materials into classes.
The top candidates are further stress-tested with hybrid-functional
  calculations and remain promising (Methods \secref{sec:method_nlhe}).

\materialclass{Intermetallics}
Many intermetallics of the formulae \ce{M_{a}X_{b}} (M: group 10 to 12
  elements; X: group 13 to 15 elements; $a$ and $b$: integers) appear to be good
  candidates.
Their crystal structures are often complex modifications of the \ce{NiAs}
  structure: \ce{Cu5Sn4} is the top-performing material, with Cu and Sn atoms
  arranged by a modulation vector, leading to low symmetry; \ce{Pd5Pb3} and
  \ce{Ni5Ge3} are isostructural to each other and have similar \abp{bs}.
As an example, we show the \ab{bcd} and its band-resolved contributions in
  \cref{fig:bcd_materials&AuPb3_band,fig:bcd_materials&AuPb3_bcd} for \ce{AuPb3};
  the list of other intermetallics is shown in \Eref{tab:BCD}.
In retrospect, the good performance of intermetallics can be attributed to the
  vast diversity of chemical compositions and complex crystal structures,
  facilitating large inversion-symmetry breaking and enhancing \ab{bcd}.

\materialclass{Noncentrosymmetric superconductors}
Several families of materials have been studied in the context of
  noncentrosymmetric superconductors, including \ce{Ru7B3}-type structures (also
  known as \ce{Th7Fe3}-type) with a hexagonal crystal structure of space group
  P6$_3$mc, \ce{IrZr3}-type (\ce{IrZr3} and \ce{RhZr3},
  \cref{fig:bcd_materials&IrZr3_band,fig:bcd_materials&IrZr3_bcd}), \ce{ABX}-type
  (A: early transition metal; B: late transition metal; X: p-block element; \eg,
  \ce{TiRhGe}, \ce{HfRuAs}, \ce{HfOsSi}), \ce{ABX2}-type (\ce{HfNiGa2},
  \ce{HfCoGa2}), and \ce{Y2Rh3Sn5}.
The combination of noncentrosymmetric structure with strong \ab{soc} is
  favourable for \ab{nlhe}.

\materialclass{Weyl semimetals}
Our results also recover some well-known Weyl semimetals, such as the \ce{TaAs}
  family\cite{Weng2015} (\ce{TaAs}, \ce{TaP}, \ce{NbAs}, \ce{NbP}) and
  \ce{WTe2}\cite{Soluyanov2015}.
These materials have Weyl points close to the Fermi energy, inducing large
  \ab{bcd}.
Particularly noteworthy is \ce{WTe2}, which has been experimentally verified to
  have strong \ab{nlhe} both in its monolayer\cite{Xu2018} and few-layer
  forms\cite{Kang2019}.

\materialclass{Others}
Many remaining materials are ternary compounds with complex crystal structures.
Notably, tantalum (specifically, the $\beta$-phase Ta), which is also a
  well-known material for \ab{she}\cite{Qiao2018}, stands out due to its
  simplicity.
However, we note that the \ab{bcd} of $\beta$-Ta is not among the largest ones
  we have identified, and we suggest that using few-layer $\beta$-Ta might
  enhance the \ab{bcd} by reducing the crystal symmetry along the $z$ direction.
\subsection{Electric polarisation and 2D electron gas}\label{sec:polar}

The effects of electric polarisation have many technological applications, such
  as the reversible hysteresis behaviour of ferroelectric materials that can be
  utilised for ferroelectric \ab{ram}.
The ``modern theory of polarisation''
  \cite{KingSmith1993,Resta1993,Vanderbilt1993,Resta2007} provides a rigorous
  understanding of such phenomena.
The experimental observable is the spontaneous polarisation, defined as the
  change in the formal polarisation between two states.
Microscopically, the formal polarisation can be obtained from the \ab{es}, $\bP
    = \bP^{\textrm{ion}} + \bP^{\textrm{el}}$.
The first term comes from the ions and is the sum of ionic charges times atomic
  positions, trivially obtained from the crystal structure.
The second term represents the electronic contribution $\bP^{\textrm{el}} =
    ({-e}/{V}) \sum_n \gamma_n$, where $e$ is the elementary charge, $V$ is the
  unit cell volume, and $\gamma_n$ is the \ab{bp} of the $n$-th band
  \ab{blochwfc}.
Since each $\gamma_n$ is equivalently the \ab{wf} centre of the $n$-th occupied
  band\cite{KingSmith1993} and their sum is an invariant, $\bP^{\textrm{el}}$ can
  be easily computed in the Wannier representation---this also helps restore a
  classical intuition of polarisation as electric dipoles per unit volume of a
  system of charged particles.

However, the difficulty now moves into the construction of \abp{wf}, which need
  to represent the isolated manifold of the occupied bands of insulators.
The \abp{mrwf} we have built indeed satisfy this requirement.
Thus, by summing the coordinates of the \ab{wf} centres, we can calculate the
  electric polarisations of these \num{5032} insulators.
As mentioned above, these values are the formal polarisation, not the
  spontaneous polarisation measured in experiments.
Still, the formal polarisation has important physical consequences: when two
  crystal structures are stacked together into a heterostructure, \abp{2deg} or
  \abp{2dhg} may appear at the interface\cite{Bristowe2014}.
A prototypical example is \ce{LaAlO3}(001)|\ce{SrTiO3}(001), where the
  interfacial \ab{2deg} displays high mobility, and sometimes magnetism or
  superconducting behaviour\cite{Ohtomo2004,Nakagawa2006}.
The theory of polar discontinuities\cite{Bristowe2014} well explains the
  formation of a \ab{2deg}: bulk \ce{SrTiO3} and \ce{LaAlO3} have formal
  polarisations of zero and half a polarisation quantum, respectively, both
  compatible with inversion symmetry\cite{Resta2007}; the discontinuity in the
  formal polarisation at the interface drives a diverging electrostatic potential
  that is compensated by interfacial charge reconstruction.

We create lattice-matched candidate heterostructures between polar and
  non-polar materials from our database of formal polarisations (Methods
  \secref{sec:method_polar}).
For conciseness, we only list major classes of polar (\Eref{tab:polar}) and
  non-polar materials (\Eref{tab:nonpolar}); their lattice-matching
  heterostructures are fully listed in Supplementary Information Part IV Table~1.1.
Noticeably, these polar/non-polar materials admit a classification based mostly
  on their chemical composition.
Here, we define classes of materials by mapping each element in the chemical
  formula of a material into the first element of that group in the periodic
  table, while keeping the ratio between elements, \eg, \ce{CdIn2Se4} and
  \ce{HgIn2Se4} are in the class \ce{\{Zn\}\{B\}2\{O\}4} (the \{X\} notation
  denotes the set of elements within the same group as X, \eg, Zn, Cd, Hg, Cn
  when X = Zn).
Using such definition, one can easily observe the trend that by substituting
  elements with same-group elements, the formal polarisation usually remains the
  same.
However, few cases escape chemical intuition, especially if space groups
  change: \eg, \ce{CdIn2Se4} has two different phases with space groups I-42m and
  P-42m, and the former has zero polarisation, while the latter has a half
  polarisation quantum.
Such cases are rare but quite interesting, since they allow to choose two
  structures with very similar compositions and chemical environments (\eg,
  \ce{CdIn2Se4} and \ce{ZnIn2Se4} are composed of same-group elements, same
  ratios in chemical formulae, and similar crystal structures); thus, their
  heterostructures are potentially easier to synthesise than heterostructures
  consisting of distinct chemistries.
Notably, the abrupt change of formal polarisation when replacing zinc (in the
  I-42m \ce{ZnIn2Se4} having zero polarisation) by cadmium (in the P-42m
  \ce{CdIn2Se4} having half polarisation quantum), provides a compelling example
  that we further explore, to show that the \ce{CdIn2Se4}|\ce{ZnIn2Se4}
  heterostructure is indeed a promising candidate for \ab{2deg}.

To capture the effects of interface termination/orientation, atomic
  reconstruction, and band alignment, we choose the ambient-condition
  experimental phase of both \ce{CdIn2Se4} and \ce{ZnIn2Se4} to build a
  heterostructure (Methods \secref{sec:heterostructure}), since (a) they have
  very similar layered atomic arrangement patterns, except that the
  $\mathbf{c}$-axis lattice parameter of \ce{ZnIn2Se4} is approximately twice
  that of \ce{CdIn2Se4} (\cref{fig:heterostructure&structure}); (b) there is only
  a \qty{0.65}{\percent} mismatch in the relaxed in-plane lattice constants.
To confirm the emergence of \ab{2deg}, we relax the \ce{CdIn2Se4}|\ce{ZnIn2Se4}
  heterostructure (8 and 4 unit cells respectively, 64 atomic layers in total)
  and analyse its \ab{es}.
At this thickness, the \ab{ldos} (\cref{fig:heterostructure&ldos}) clearly
  shows the emergence of a \ab{2deg} and a \ab{2dhg} at the interfaces 1 and 2,
  respectively, with a potential drop slope in the two layers.
The projected \ab{bs} (\cref{fig:heterostructure&band}) confirms that the
  metallic states crossing the Fermi energy indeed originate from the electronic
  states localised at the two interfaces, residing within the band gaps of the
  bulk materials.
Repeating the calculation for \ce{CdIn2Se4} films of 1 to 8 unit cells shows
  that metallic interface states of electron and hole character are present at
  every thickness, and that from about four unit cells the two are separated by a
  gapped interior, their residual overlap then falling by more than an order of
  magnitude per added unit cell (Supplementary Information Part IV Section~3).

More generally and beyond this specific example, the \ce{\{Zn\}\{B\}2\{O\}4}
  family provides a wide range of 24 materials/phases combinations
  (Supplementary Information Part IV Table~1.1), that can be obtained by
  substituting elements with their same-group neighbours, \eg, \ce{ZnAl2Te4} and
  \ce{HgGa2Te4}.
This diversity allows for several combinations of different lattice parameters
  and electronic band alignments, promoting fine-tuning and tailored design of
  the properties of \ab{2deg}/\ab{2dhg}.
Moreover, these materials are also lattice-matched with well-known non-polar
  materials such as perovskites (\ce{SrTiO3} and \ce{BaSnO3}), which could be
  used as substrates, facilitating the growth of such materials on top of
  commercially available single crystals.
In addition to the \ce{\{Zn\}\{B\}2\{O\}4} family, \ce{Ca2BrN}|\ce{MoS2} and
  \ce{ZnS}|\ce{WSe2} are also worth further exploration, as their substrates are
  widely-available van der Waals materials.
In Supplementary Information Part IV Table~1.1, we list all the \num{63}
  classes (\num{214} polar structures) of \num{2116} lattice-matched
  heterostructures predicted to exhibit polar discontinuities.
These materials are promising candidates for exploring the physics of
  \ab{2deg}/\ab{2dhg} in future experiments.
\section{Discussion}

Our large-scale database of \abp{mlwf} serves as an faithful and compact
  representation of the \ab{es} of the vast and practically useful range of
  unique, stoichiometric, and experimentally known non-magnetic inorganic
  materials.
Upon this foundation, a broad range of materials properties can be efficiently
  computed or predicted using the mature set of codes and tools developed by the
  community into a \ab{wfse}\cite{Marrazzo2024}.
We showcase the power and versatility of this approach for three distinct
  materials-discovery challenges: \alp{te}, \al{nlhe}, and \al{2deg} at
  heterostructure interfaces.
Beyond these studies, the methodology is inherently scalable, enabling
  exploration of larger experimental/theoretical structural databases and/or a
  wider spectrum of physical properties.
Looking ahead, the integration of machine learning techniques with our openly
  accessible \ab{mlwf} databases holds great promise for predicting novel
  materials with bespoke \ab{es} and functionalities.
We envision that widespread deployment of Wannier-based
  approaches\cite{Marzari2012,Marrazzo2024}, in synergy with experimental
  validation, will deepen our understanding of quantum materials and unlock novel
  frontiers in materials discovery.

\newrefsegment

\section{Methods}\label{sec:methods}

\subsection{Crystal structures and \glsentryplural{bs}}

We started with \num{34198} crystal structures from the
  \af{mc3d}\cite{huber_mc3d_2025} (version \texttt{PBEsol-v1}), in which the
  structures were fully relaxed using \ab{dft} at the PBEsol level.
These structures cover all the inorganics in the \ab{mc3d} with primitive cell
  containing up to 64 atoms, excluding lanthanides and actinides.
We further computed the \ab{ks} \abp{bs} of these materials, and stored the
  \ab{scf} charge densities.
All the calculations were carried out using the \texttt{PWscf} code within the
  \ab{qe}\cite{Giannozzi2009} distribution.
The pseudopotentials were taken from the \af{sssp} library (version PBEsol
  Efficiency v1.1)\cite{Prandini2018}, which is a curated pseudopotential library
  designed for \ab{ht} calculations, validated through a set of comprehensive
  tests against all-electron results\cite{Bosoni2024}.
The \ab{ht} calculations were managed by \ab{aiida}\cite{Huber2020,Uhrin2021}
  together with the \ab{aqe} plugin
  (\url{https://github.com/aiidateam/aiida-quantumespresso}).

\subsection{\Glsfmtlongpl{wf}}

The \abp{pdwf} were obtained using the \ab{w90}\cite{Pizzi2020} code, while the
  \abp{mrwf} were obtained using the \ab{wjl} code
  (\url{https://github.com/qiaojunfeng/Wannier.jl}).
The \ab{aww} (\url{https://github.com/aiidateam/aiida-wannier90-workflows})
  plugin was used for automation, using the algorithms from
  \Rcite{Qiao2023a,Qiao2023b}.
Semicore states from pseudopotentials were excluded from Wannierisations,
  except for some cases where the semicore states overlap with the valence
  states; if that occurs, all the semicore states were Wannierised as well.
A regular \ab{kpt} mesh was used for the Wannier calculations, with a \ab{kpt}
  spacing of \qty{0.2}{\per\angstrom} along the three reciprocal lattice vectors,
  as selected by the protocol in \Rcite{Vitale2020,Qiao2023a}.

Since the overlap matrices (\verb|mmn| file), the initial projection matrices
  (\verb|amn| file), and eigenvalues (\verb|eig| file) together are too large in
  terms of file size, they were not stored in the final databases.
The following quantities were automatically recorded by \ab{aiida} and stored in
the databases:
\begin{inparaenum}[(1)]
  \item crystal structures,
  \item all the input parameters as \ab{python} dictionaries,
  \item all the raw output files of the codes,
  \item the eigenvalues of \ab{scf}/\ab{nscf} calculations,
  \item the \ab{fe} of \ab{scf} calculations,
  \item \ab{mlwf} spreads and centres,
  \item Wannier-interpolated \abp{bs}.
\end{inparaenum}
In addition, we also stashed (\ie, stored directly on permanent locations on the
supercomputer because of their larger file size, rather than retrieving them to
the \ab{aiida} database):
\begin{inparaenum}[(1)]
  \item Wannier-gauge Hamiltonians $\braket{ \wmZero | \hat{H} | \wnR }$,
  \item Wannier-gauge position operators $\braket{ \wmZero | \hat{\br} | \wnR }$,
  \item
  real-space \abp{wf} on a truncated uniform mesh centred around \ab{wf} centres.
\end{inparaenum}
The Hamiltonian and position operators are particularly important as they can
  be reused in later materials property calculations using \ab{wi}.

\subsection{Thermoelectrics}\label{sec:method_thermo}

For the screening process, we first removed materials containing hydrogen,
  since these are often structures containing water, or their original crystal
  structures from \as{icsd}/\as{cod}/\as{mpds} often contain no atomic
  coordinates for the hydrogen atoms, due to the experimental difficulty of
  precisely measuring the position of very light elements\cite{reents_2026}.
Moreover, hydrogen-containing structures tend to decompose at high
  temperatures, thus they are not ideal candidates for \ab{te} applications.
Then, materials with \ab{ks} band gap smaller than
  \qty{30}{\milli\electronvolt} were removed (as they are mostly metals or
  semi-metals), since \ab{te} materials are often small-gap semiconductors.
Next, we removed structures with low Wannierisation quality, as measured by the
  average bands distance $\eta_2$\cite{Qiao2023a} between \ab{dft} and
  Wannier-interpolated bands (for all energies up to $\ef$ +
  \qty{2}{\electronvolt}): materials with $\eta_2 \le$
  \qty{30}{\milli\electronvolt} were kept.

The \abp{bte} were solved using the \texttt{BoltzWann}\cite{Pizzi2014} module
  of \ab{w90}.
We used an adaptive smearing width\cite{Yates2007}, $\eta_{n{\bf
          k}}=\alpha\vert \nabla_{\bk} \varepsilon_{n{\bk}} \vert \Delta \bk$, which
  depends on the band velocity $\nabla_{\bk} \varepsilon_{n{\bk}}$ and the
  spacing $\Delta \bk$ between neighbouring \abp{kpt}, with the dimensionless
  factor $\alpha$ set to \num{0.6} to achieve the best convergence.
This adaptive smearing ensured both accurate capture of the fine details around
  band edges, and enough smoothness for the \ab{dos}/\ab{te} quantities across
  the whole energy range.
The \ab{kpt} mesh spacing was set to \qty{0.01}{\angstrom^{-1}}, \ie, sampling
  \num{100} \abp{kpt} for a reciprocal lattice vector of length
  \qty{1}{\angstrom^{-1}}; this led to very dense grids (millions of \abp{kpt}),
  which was needed to ensure convergence.
We used a \ab{crta} with $\tau=$\qty{10}{\femto\second}.
The energy range for the chemical potential was set to
    [\ab{vbm}$-\qty{4}{\electronvolt}$, \ab{cbm}$+\qty{4}{\electronvolt}$] with a
  step size of \qty{5}{\milli\electronvolt}, covering a broad range of energies.
The temperature range was chosen to be \qtyrange{100}{1300}{\kelvin}, with a
  step size of \qty{50}{\kelvin}.

The \ab{pf} was then calculated by multiplying the matrices $\sigma S$ and $S$
  from \texttt{BoltzWann}'s outputs, leading to a rank 4 tensor $\sigma S^2 (\mu,
    T, \alpha, \beta)$ where $\mu$ is the chemical potential, $T$ is the
  temperature, and $\alpha$ and $\beta$ denote two Cartesian directions ($x, y,
    z$).
We limited the doping to the range \qtyrange{0}{1e20}{\cm^{-3}} for both
  electron and hole doping.
From the doping concentration, the volume of the crystal structure, and the
  \ab{dos} from \texttt{BoltzWann}, we computed the lower and upper bounds of the
  chemical potential both for hole and electron doping.
We focused on the mid-temperature regime of \qtyrange{100}{600}{\kelvin}, since
  structures might not be stable at higher temperatures.
Since the principal axes of the tensor $\sigma S^2$ could be different from the
  Cartesian axes used for defining the crystal unit cell, we selected the $3
    \times 3$ matrix $\sigma S^2$ which had the largest norm across the whole
  energy and temperature ranges, and diagonalised it to obtain the rotation
  matrix in the 3D space identifying the principal axes of the \ab{pf}; to be
  consistent, this rotation matrix was then used to rotate all the \ab{te}
  quantities.
Note that we used a single rotation matrix for all the energy and temperature
  ranges, to avoid numerical issues of diagonalisation when the \ab{pf} was small
  for some $\mu$ and $T$.
We further removed materials whose largest conductivity $\sigma$ was smaller
  than \qty{200}{\siemens\per\meter} (with doping $\le$ \qty{1e20}{\cm^{-3}} and
  $\qty{100}{\kelvin} \le T \le \qty{600}{\kelvin}$), as often these materials
  were prone to numerical instabilities when computing the Seebeck coefficient
  $S$, which was obtained by inverting the $\sigma$ matrix and multiplying with
  the $\sigma S$ matrix, $S = \sigma^{-1} (\sigma S)$.

After all the filtering, we obtained \num{9107} materials for electron doping
  and \num{9131} materials for hole doping.
Finally, we sorted materials by their maximum \ab{pf} (among the three
  principal axes) in the aforementioned doping and temperature range, plotted the
  statistics in \cref{fig:te_statistics} and tabulated the top materials in
  \Eref{tab:TE}.

We also carried out hybrid functional calculations for few top materials
  (Supplementary Information Part II Section~3), to cross-check the results
  obtained with the PBEsol functional.
The hybrid functional increases the band gaps, but the thermoelectric
  properties are mostly unchanged.
Therefore, the materials classification and ranking are reliable.

\subsection{\Glsfmtlong{nlhe}}\label{sec:method_nlhe}

The \ab{bcd} is defined as
  \begin{equation}
  D_{b d} = \sum_n \int \odif{\bk} \,
              \fnk \pdv{\Omega_{n \bk, d}} {\bk_{b}} \,,
              \label{eq:berry_curv_dipole}
  \end{equation}
  where $b, d \in \{x, y, z\}$,
  $n$, $\bk$, $\fnk$, and $\Omega_{n \bk, d}$
  are the band index, \ab{kpt},
  Fermi-Dirac distribution, and \ab{bc}, respectively.
The \ab{bcd} is particularly challenging to converge due to the very sharp
  features it displays in small regions of the \ab{bz}.
To balance between precision and computational cost, we adopted an iterative
  refinement algorithm as implemented in
  \texttt{wannier-berri}\cite{Tsirkin2021}.
Essentially, when the \ab{bcd} value exceeds a predefined threshold, the
  algorithm will generate a local \ab{kpt} mesh centred on that \ab{kpt}, with a
  higher density.
The procedure was repeated until the integral did not change within a
  threshold.
This resulted in a much smoother, converged curve of \ab{bcd} versus chemical
  potential.

Note that \abp{mlwf} were obtained without considering magnetism; thus, they
  obey \ab{trs}.
If inversion symmetry also exists, the \ab{bc} vanishes at every \ab{kpt},
  resulting in zero \ab{bcd}.
However, for structures without inversion symmetry, even though the integral of
  the \ab{bc} over the \ab{bz} is zero, the \ab{bcd} can still be non-zero.
Since the band gap induced by the \ab{soc} often enhances the \ab{bc}, the
  inclusion of \ab{soc} is thus essential for a quantitatively accurate
  evaluation of the \ab{bcd}.
However, \ab{soc} significantly increases the computational cost of the whole
  calculations.
Therefore, in an \ab{ht} approach, we adopted a two-step procedure: we first
  performed an initial coarse-grained screening with our \ab{mlwf} Hamiltonian
  database (without \ab{soc}) to filter out materials with non-zero \ab{bcd},
  then continued with a second round of Wannierisations and \abp{wi} including
  \ab{soc} for the filtered materials.

More specifically, we computed the \ab{bcd} on top of the \ab{wf} database (not
  including \ab{soc} effects) with a \ab{kpt} density of
  $\qty[parse-numbers=false]{2\pi/125}{\angstrom^{-1}} \approx
    \qty[parse-numbers=false]{0.05}{\angstrom^{-1}}$ (\ie, \num{125} \abp{kpt} per
  direction for a cubic lattice with a lattice constant of \qty{1}{\angstrom}),
  resulting in \num{14567} successful calculations.
The \ab{kpt} density might not have been sufficient for full convergence of the
  \ab{bcd}, but it provided a quick preliminary filter to remove materials with
  vanishingly small \ab{bcd}.
We then kept the top \num{62} materials, since \ce{WTe2} was ranked at position
  62 (note that even though in experiments monolayer or few-layer \ce{WTe2} are
  the most well-known \ab{nlhe} materials, we still used \ab{3d} bulk \ce{WTe2}
  as a reference material to be compared with the others).
Moreover, noting that the family of \ce{TaAs} Weyl semimetals (\ce{TaAs},
  \ce{TaP}, \ce{NbAs}, \ce{NbP}) were outside of the top \num{62} materials
  (rankings are between \num{200} and \num{300}), we explicitly added them back
  as reference materials.
Next, we checked manually the experimental literature for these selected
  materials and excluded those that had large change of volume (we used 6\% as
  the threshold) after \ab{dft} geometry optimization, or the experimentally
  reported phase was measured at high temperature or high pressure, or the
  crystal structure from \as{icsd}/\as{cod}/\as{mpds} databases was unreliable,
  \etc, to make sure the remaining materials have a high chance of experimental
  feasibility.
The reason for excluding a specific material is explicitly listed in
  Supplementary Information Part III Table~1.2.1.

In the end, we were left with the \num{43} materials as listed in
  Supplementary Information Part III Table~1.1.1, to be studied in
  detail.
For these, we computed \ab{dft} \abp{bs} and Wannierised these materials using
  \texttt{PseudoDojo}\cite{pseudodojo} (version PBE fully-relativistic v0.4)
  pseudopotentials including \ab{soc} effects (note that although in this work we
  used the algorithm of \Rcite{Qiao2023a} for \ab{soc} cases, an extended
  method\cite{Jiang2025} with additional initial projectors for \abp{pdwf} could
  be useful for future \ab{ht} Wannierisation fully considering \ab{soc}).
We computed the \ab{bcd} using the Fermi surface integration (\ie, computing
  derivatives on the occupation function instead of \ab{bc}, an equivalent form
  of \cref{eq:berry_curv_dipole}) with a very dense
  $\qty[parse-numbers=false]{2\pi/800}{\angstrom^{-1}} \approx
    \qty[parse-numbers=false]{0.0078}{\angstrom^{-1}}$ \ab{kpt} mesh together with
  \num{20} steps of iterative refinement, and a Fermi-Dirac smoothing function
  with temperature of \qty{50}{\kelvin} on the \ab{bcd} curve to ensure precise
  convergence.
The final \ab{bcd} values are listed in Supplementary Information Part III Table~1.1.1.

In \cref{fig:bcd_materials}, the \ab{bs} is coloured by the value of \ab{bcd}
  per \ab{kpt} and band, \ie, the integrand of \cref{eq:berry_curv_dipole}.
To better visualise the contributions, we applied a symlog scale to the
  \ab{bcd} values, normalised them by their maximum value, and used that to
  colour the bands.
In addition, since \ab{bcd} contributions often cancel out between pairs of
  bands degenerate in energy, we applied a sliding window (for neighbouring bands
  within \qty{\pm 25}{\milli\electronvolt}) to average the \ab{bcd} value (\ie, a
  convolution to hide local variations but reveal the trend of the quantity,
  similar to the effect of the Fermi-Dirac smoothing function mentioned above),
  so that we can focus on regions where \ab{bcd} contributes constructively in
  the \ab{bs}.

To check the effect of exchange-correlation functionals on \ab{bcd}, we compare
  the \ab{bcd} computed with the PBE functional and the hybrid functional for few
  top materials (Supplementary Information Part III Section~3).
Unlike thermoelectric materials, which are insulators, the \ab{nlhe} materials
  are mostly metals, and depend more sensitively on the details of the band
  structure around the Fermi energy.
The exact value of \ab{bcd} at Fermi energy can be different from PBE, but the
  order of magnitude and the overall trend of the \ab{bcd} curve are still
  similar.
Therefore, the materials classification and ranking remain valid.

\subsection{Electric polarisation}\label{sec:method_polar}
Once we have Wannierised the \ab{vb} using \abp{mrwf}, computing formal
  polarisation is very straightforward---a simple sum of integers times vector,
  where the vectors are the coordinates of atomic positions or \ab{wf} centres,
  and the integers are the charge of the ions or $-1$ for \abp{mlwf}.
A small complication arises from the use of \abp{pp}: since the core electrons
  are removed, we need to use the pseudised nuclear charge (\ie, the true atomic
  number from periodic table minus the number of core electrons).
If semicore states are excluded from Wannierisation, the number of semicore
  states need to be subtracted as well (note also the spin degeneracy of $2$).

We successfully obtained the \abp{mrwf} (for \ab{vb} and \ab{cb}, respectively)
  of \num{5032} insulators, and computed the formal polarisation for each
  structure.
After manually checking the calculations, we kept \num{4909} materials,
  removing systems that were erroneously classified as insulators (due to the
  finite sampling of the \ab{kpt} path used in the preliminary band-gap check,
  but were in fact metallic), or cases with large $\eta_2$ errors\cite{Qiao2023a}
  in the Wannier-interpolated bands, or with an incorrect exclusion of semicore
  states.
For the latter case, semicore states of different species might overlap in
  energy, and partially excluding only a subset could lead to large
  band-interpolation errors of semicore states, even if the Wannier-interpolated
  bands close to the Fermi energy are faithfully reproduced; in such cases, the
  sum of Wannier centres does not correspond to the formal polarisation of the
  material; therefore, semicore states should be either fully excluded or fully
  included in the Wannierisation.

We then constructed lattice-matching heterostructures by pairing two 3D
  crystals, one as a film layer (with half polarisation quantum) and the other as
  a substrate layer (with zero polarisation).
First, to focus only on the most promising heterostructures, we kept materials
  with band distance $\eta_2$\cite{Qiao2023a} (or
  $\eta_\textrm{isolated}$\cite{Qiao2023b}) $\le$ \qty{30}{\milli\electronvolt}
  for both \ab{vcb} and \ab{vb} only, which left us with \num{4819} materials out
  of the \num{4909} insulators.
Second, we selected simple structures with a number of atoms per primitive cell
  $\le 8$, leaving \num{1498} materials.
Third, we removed hydrogen-containing materials, as these often had inaccurate
  hydrogen positions in the original experimental crystal structure databases or
  were not stable at ambient condition---this left us with \num{1406} materials.
We further classified these materials into two groups, according to their
  formal polarisation: \num{465} materials with half polarisation quantum (if at
  least one component of the polarisation vector equalled half polarisation
  quantum), and \num{691} materials with zero polarisation; the remaining
  \num{250} materials had formal polarisation that was neither half nor zero
  polarisation quantum (\eg, with 3-fold rotational symmetry, the polarisation
  can be quantised to multiples of $1/3$ of the polarisation quantum).
We then manually checked the original experimental references describing the
  crystal structure synthesis and removed materials that were not stable at
  ambient condition, had large change of volume after \ab{dft} geometry
  optimization, had been characterised at high temperature or high pressure, or
  whose crystal structure from the \as{icsd}/\as{cod}/\as{mpds} databases was
  unreliable.
This resulted in \num{310} polar structures and \num{450} non-polar structures.
Last, we only kept materials with \ab{ks} band gap $\ge$
  \qty{0.5}{\electronvolt}, as the heterostructures should consist of good
  insulators to allow for the formation of an electron/hole gas at the
  interfaces.
These screening steps produced \num{277} structures with half polarisation
  quantum and \num{394} zero-polarisation structures.

We adopted the following
procedure to select the pairs of structures:
\begin{inparaenum}[(1)]
  \item Created the conventional cell from the primitive cell using the \texttt{pymatgen} code\cite{Ong2013}.
  \item Cut the \ab{3d} crystals with low Miller indices (i.e., with each index
    being $-1$, $0$ or $1$), since it is easier to experimentally grow thin films
    with low Miller indices.
  \item Generated surface unit cells for both the film and the substrate.
  \item Paired two structures, requiring small lattice mismatch: (a) the
    interface cell area matched, \ie, $\textrm{abs}(A_f / A_s - n_s / n_f) \le
      0.09$, where $A_f$ and $A_s$ are the surface unit cell areas of the film and
    substrate, and $n_f$ and $n_s$ are the numbers of surface unit cells in the
    matching interface unit cell of the film and substrate, respectively; (b) the
    two in-plane interface unit cell vectors of the film and substrate had similar
    norms (their ratio minus 1 $\le 0.01$) and the angles (between the two surface
    unit cell vectors) of the film and substrate were similar (their ratio minus 1
    $\le 0.01$).
  \item The interface unit-cell area was smaller than \qty{40}{\angstrom^2}.
  The reason of the last criterion is that, in principle, one can generate a
    large interface unit cell to reduce the lattice mismatch.
  However, a small interface unit cell with small mismatch is more likely to be
    synthesised in experiments.
  \item For each pair of matching structures, there could be multiple
    configurations of the interface unit cell.
  In such cases, we kept only the one with the smallest matching area, the
    smallest von Mises strain\cite{Mises1913}, and the smallest Miller indices.
\end{inparaenum}
These steps led to \num{2116} heterostructures.
Note that we adopted quite strict criteria in our procedure to maximise the
  experimental feasibility and to minimise the number of configurations that
  needed to be explicitly explored.

\subsection{\ce{CdIn2Se4}|\ce{ZnIn2Se4} heterostructure}\label{sec:heterostructure}
The ternary adamantine \ce{AB2X4} semiconductors are a class of tetrahedrally
  coordinated ordered-vacancy compounds similar to the zincblende structure.
Experimentally, \ce{CdIn2Se4} can be synthesised into several different phases,
  the most common $\alpha$-phase is a tetragonal pseudocubic structure with space
  group P-42m (No.~111) \cite{David2014}.
Its experimental (MPDS structure ID = S1605351 \cite{Zmiy2004}) in-plane
  lattice constant is $a = \qty{5.8151}{\angstrom}$, and the out-of-plane lattice
  constant is $c = \qty{5.8014}{\angstrom}$ (note however that other experiments
  report instead $a = c = \qty{5.8185}{\angstrom}$\cite{David2014}).
Our \ab{dft} PBEsol relaxed structure has $a = \qty{5.7802}{\angstrom}$ and $c
    = \qty{5.9051}{\angstrom}$, whose volume changes only by \qty{0.57}{\percent}
  compared to the MPDS experimental structure, which is our starting point for
  \ab{dft} relaxation.
For \ce{ZnIn2Se4}, the experimentally synthesised phase (MPDS structure ID =
  S1721406 \cite{Bozhko2010}) is a tetragonal structure with space group I-42m
  (No.~121), whose in-plane lattice constant is $a = \qty{5.708}{\angstrom}$ and
  out-of-plane lattice constant is $c = \qty{11.407}{\angstrom}$ (note that other
  experiments report $a = \qty{5.7095}{\angstrom}$ and $c =
    \qty{11.449}{\angstrom}$ \cite{Trah1985}).
Our PBEsol relaxed structure has $a = \qty{5.7425}{\angstrom}$ and $c =
    \qty{11.2777}{\angstrom}$, whose volume changes only by \qty{0.065}{\percent}
  compared to the MPDS structure.
Comparing the \ce{CdIn2Se4} and the \ce{ZnIn2Se4} structures, they have very
  similar atomic arrangement (\cref{fig:heterostructure&structure}), but the
  \ce{ZnIn2Se4} unit cell volume is roughly twice than that of \ce{CdIn2Se4}.
Considering there is only a \qty{0.65}{\percent} mismatch in the relaxed
  in-plane lattice constants, the heterostructure shows very promising
  feasibility for experimental epitaxial growth.
Moreover, both are reported as ambient-condition phases, thus potentially easy
  to synthesise.
Another heterostructure worth mentioning is the P-42m polar phase \ce{CdIn2Se4}
  with the non-polar I-42m phase \ce{CdIn2Se4}, that achieves polar discontinuity
  within the same material.
However, experimentally growing the same material with two different phases in
  the same heterostructure might be challenging.
We therefore focused on the heterostructure of \ce{CdIn2Se4} and \ce{ZnIn2Se4}.

To create the heterostructure, we thus stacked the two materials along the
  $c$-axis, and fixed the in-plane lattice constant to that of \ce{ZnIn2Se4},
  which was regarded as the non-polar substrate material.
There are two different configurations of stacking interfaces, In-Se-In or
  Zn-Se-Cd, shown as interface 1 and 2 in \cref{fig:heterostructure&structure},
  respectively.
One could choose to set the two interfaces in the heterostructure to be the
  same or different.
The former has non-stoichiometric composition, while the latter has
  stoichiometric composition (i.e., integer multiples of \ce{ZnIn2Se4} and
  \ce{CdIn2Se4} units).
The same-interface configuration has no potential drop across the
  heterostructure, as the interfacial polarisation at the two interfaces cancel
  each other.
Therefore, we chose to use the stoichiometric different-interface
  configuration, where the potential drop could induce a \ab{2deg}, as shown in
  \cref{fig:heterostructure&structure}.
We fixed the in-plane lattice constant and fully relaxed the out-of-plane
  lattice constant and internal atomic positions for a heterostructure of 4
  \ce{ZnIn2Se4} unit cells and 8 \ce{CdIn2Se4} unit cells, \num{112} atoms in
  total.
\section{Data availability}
At the time of publication, all data will be disseminated under our extensive
  FAIR protocols, with the entire \ab{aiida} repository made available in
  Materials Cloud Archive, the curated data made available in Materials Cloud
  Discover, and the raw data together with the full provenance, inputs, and
  outputs of each calculation made available in Materials Cloud Explore.

While this work is being reviewed, previews of the data can be accessed here;
  \eg, the ``Wannierisation'' section:
  \url{https://wannier.discover-mc3d.pages.dev/details/mc3d-50742/pbesol-v2},
  \url{https://wannier.discover-mc3d.pages.dev/details/mc3d-43521/pbesol-v1},
  \url{https://wannier.discover-mc3d.pages.dev/details/mc3d-73573/pbesol-v1}.

\section{Code availability}
All codes used for this work are open-source; the latest stable versions can be
  downloaded at \url{http://www.wannier.org/} for \ab{w90},
  \url{https://www.quantum-espresso.org/} for \ab{qe},
  \url{https://www.aiida.net/} for \ab{aiida}, and
  \url{https://github.com/aiidateam/aiida-wannier90-workflows} for \ab{aww}.
The \ab{mrwf} method is implemented in the open-source \ab{julia} package
  \ab{wjl}, available at \url{https://github.com/qiaojunfeng/Wannier.jl}.

\printbibliography

\section{Acknowledgements}
We thank Kristjan Eimre and Bud Macaulay for support in preparing the
  visualization of the data on Materials Cloud Discover page.

\section{Author contributions}
J.~Q.
implemented the method and carried out the calculations.
G.~P.
and N.~M.
supervised the project.
All authors analysed the results and contributed to writing the manuscript.

\section{Funding}
We acknowledge financial support from the NCCR MARVEL (a National Centre of
  Competence in Research, funded by the Swiss National Science Foundation, grant
  No.
205602) and from the Swiss National Science Foundation (SNSF) Project Funding
(grant 200021E\smallunderscore{}206190 FISH4DIET).
J.~Q.
acknowledges support from the HORIZON-RIA 2D-PRINTABLE (proposal number:
101135196), and this work has received funding from the Swiss State
Secretariat for Education, Research and Innovation (SERI).
N.~M.
acknowledges support from MaX - Materials design at the Exascale
under grant agreement No. 101093374.
The work is also supported by a pilot access grant from the Swiss National
  Supercomputing Centre (CSCS) on the Swiss share of the LUMI system under
  project ID ``PILOT MC EPFL-NM 01'', a CHRONOS grant from the CSCS on the Swiss
  share of the LUMI system under project ID ``REGULAR MC EPFL-NM 02'', and grants
  from the CSCS under project IDs s0178 and lp64.

\section{Competing interests}
The authors declare no competing interests.

\clearpage
\onecolumn
\section{Extended Data}
\setcounter{figure}{0}
\setcounter{table}{0}
\renewcommand*{\figurename}{Extended Data Fig.}
\renewcommand*{\tablename}{Extended Data Table}

\begin{figure*}[ht]
  \centering
  \includegraphics[width=0.5\linewidth]{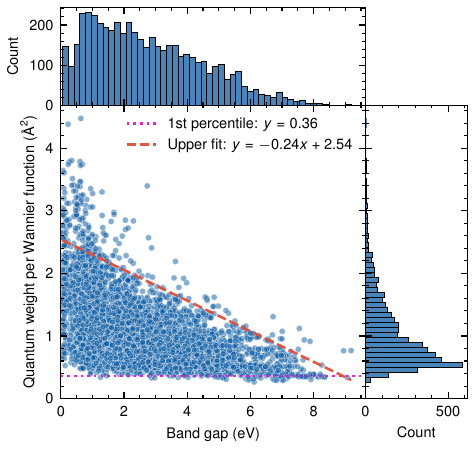}
  \caption{\textbf{Statistics of the quantum weight per \abh{vb} \alp{wf}.}
    The quantum weight is the gauge-invariant part of the \af{wf} spread
      ($\Omega_{\textrm{I}}$\cite{Marzari1997}); it is divided by the number of
      \abp{wf} in each calculation, to be comparable across materials.
    These \abh{vb} \abp{wf} are obtained from the \af{mrwf} database of \num{5032}
      insulators.
    The dotted magenta line corresponds to the \nth{1} percentile
      (\qty{0.36}{\angstrom^2}); the dashed orange line is the fit of \nth{95}
      percentile of each binned values.
    The upper and right panels show the histograms of the Kohn-Sham band gap and
      quantum weight, respectively.
  }
  \label{fig:quantum_weight}
\end{figure*}
\clearpage

\begin{table}[ht]
  \caption{\textbf{Materials with large power factors.}
    A superscript * denotes experimentally confirmed \al{te} materials, while a
      superscript $\dagger$ denotes materials for which theoretical \al{te}
      properties have been reported.
    Materials in bold are novel materials discovered in our study; \ie, they are
      recommended based on their novelty and reliability of the crystal structures.
    The number after the formula indicates the material's performance ranking in
      our screening.
    A more detailed table including the original database ID is reported in
      Supplementary Information Part II Tables~1.1.1 and~1.2.1.
    Note that at variance with the main text, we adopt the IUPAC convention to be
      consistent across materials; these might have different ordering of elements,
      \eg, \ce{AuSiP} in main text becomes \ce{SiPAu} here.
  }
  \label{tab:TE}
  \centering
  \includegraphics{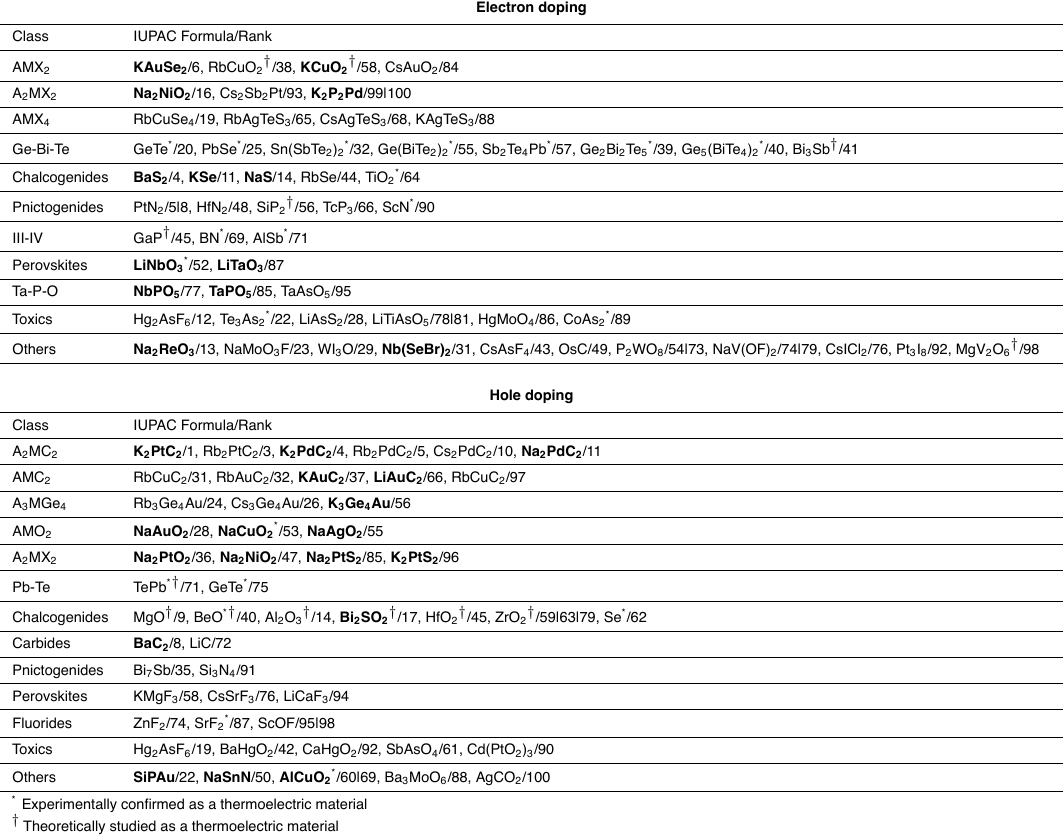}
\end{table}
\clearpage

\begin{table}[ht]
  \caption{\textbf{Materials with large \glsxtrlong{bcd}.}
    The formulas are sorted by the absolute value of \al{bcd} (considering
      \al{soc}) in descending order in each row, as indicated by the rank number
      after the formula.
    Bold formulas identify the recommended materials based on their novelty.
    The Weyl row reproduces well-known materials.
    A more detailed table including the original database ID is reported in
      Supplementary Information Part III Table~1.1.1.
    Note that at variance with the main text, we adopt the IUPAC convention to be
      consistent across materials; these might have different ordering of elements,
      \eg, \ce{IrZr3} in main text becomes \ce{Zr3Ir} here.
  }
  \label{tab:BCD}
  \centering
  \includegraphics{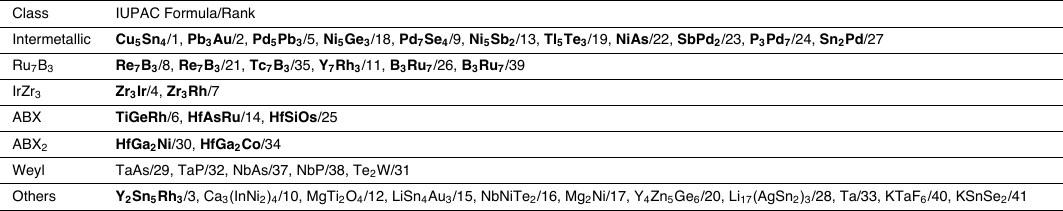}
\end{table}
\clearpage

\begin{table}[ht]
  \caption{\textbf{Structures with half polarisation quantum.}
    The table is restricted to classes including three and more materials, see
      Supplementary Information Part IV Table~1.1 for the full list, and
      Supplementary Information Part IV Section~2 for detailed descriptions of
      the matching heterostructures (Miller indices, strain, \etc).
    The class is obtained by replacing the element in the chemical formula by the
      first element in the periodic table that has the same group number; we add
      curly brackets around the element name to indicate that it represents the set
      of elements in that group.
    Note that at variance with the main text, we adopt the IUPAC convention to be
      consistent across materials; these might have different ordering of elements,
      or add parenthesis, \eg, \ce{CdIn2Se4} in main text becomes \ce{Cd(InSe2)2}
      here.
  }
  \label{tab:polar}
  \centering
  \includegraphics{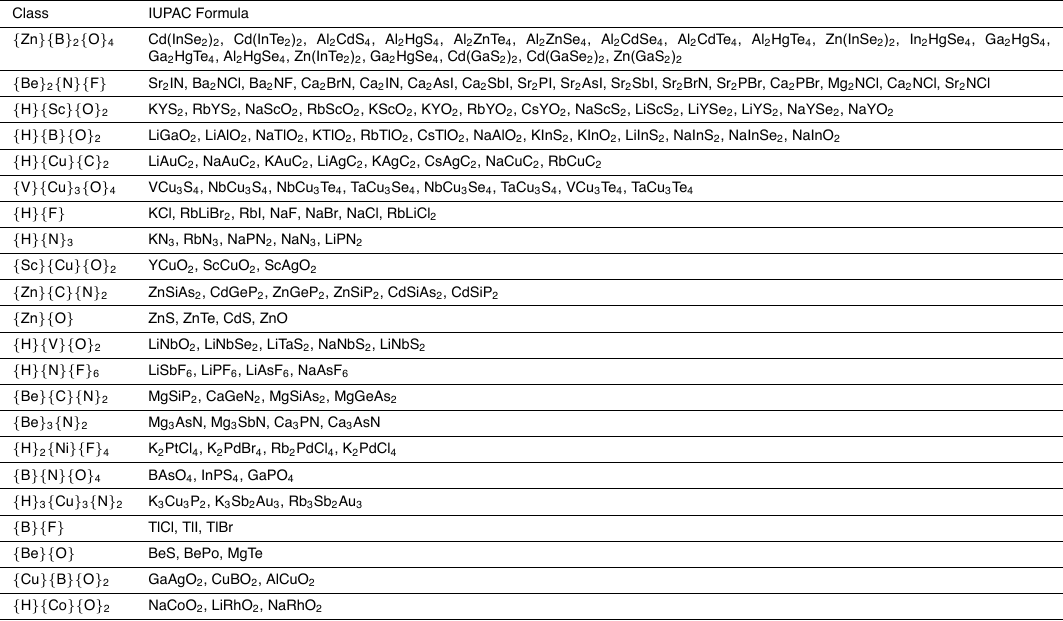}
\end{table}

\clearpage

\begin{table}[ht]
  \caption{\textbf{Structures with zero polarisation.}
    The table is restricted to classes including three and more materials, see
      Supplementary Information Part IV Table~1.1 for the full list, and
      Supplementary Information Part IV Section~2 for detailed descriptions of
      the matching heterostructures (Miller indices, strain, \etc).
    See the caption of Extended Data \cref{tab:polar} for explanation of the class
      naming and chemical formula conventions.
  }
  \label{tab:nonpolar}
  \centering
  \includegraphics{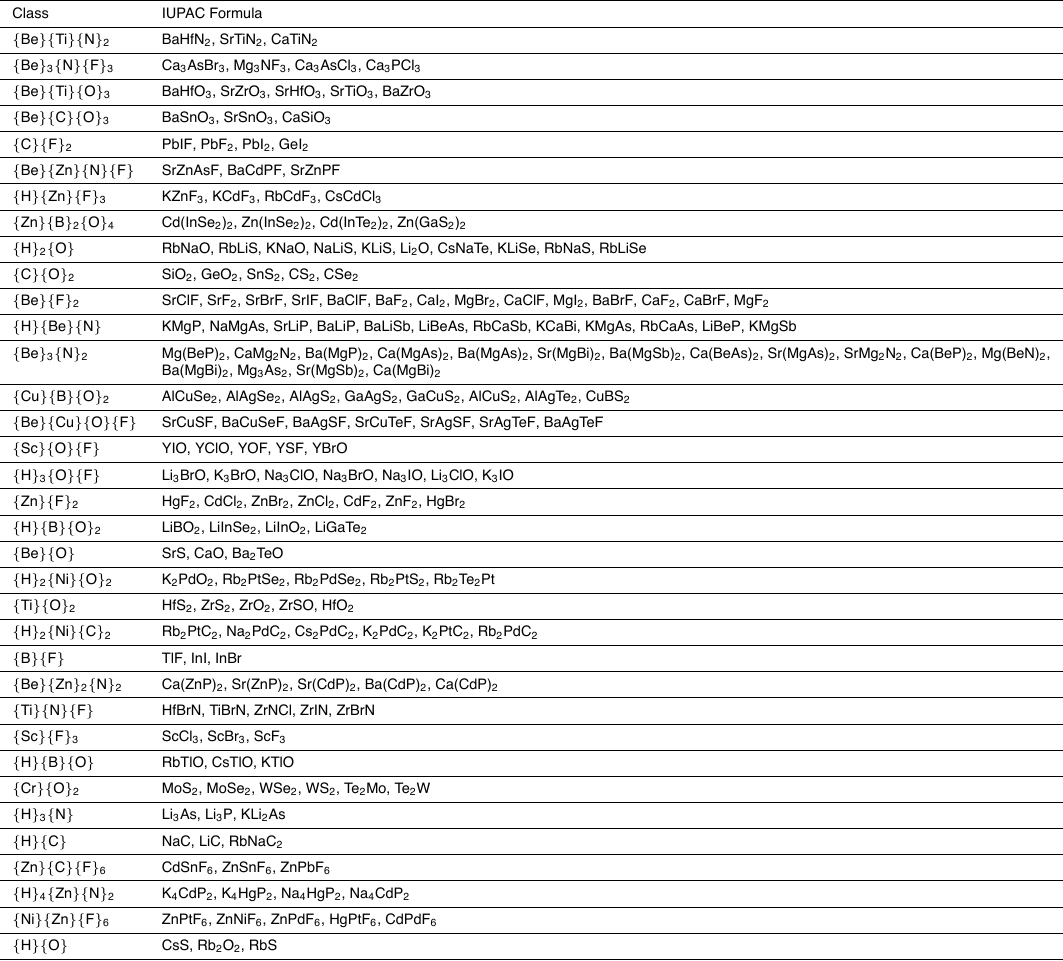}
\end{table}

\end{document}